\documentclass[11pt]{article}

\usepackage[margin=1in]{geometry}
\usepackage[T1]{fontenc}
\usepackage{lmodern}
\usepackage{microtype}
\usepackage{float}
\usepackage{graphicx}

\usepackage{amsmath,amssymb,amsthm,mathtools}
\usepackage{mathrsfs}

\usepackage{enumitem}
\usepackage{xcolor}
\usepackage[
    colorlinks=true,
    linkcolor=blue,
    citecolor=blue,
    urlcolor=blue
]{hyperref}
\usepackage[nameinlink,noabbrev]{cleveref}
\usepackage{hyperref}

\numberwithin{equation}{section}

\theoremstyle{plain}
\newtheorem{theorem}{Theorem}[section]
\newtheorem{proposition}[theorem]{Proposition}
\newtheorem{lemma}[theorem]{Lemma}

\theoremstyle{definition}

\theoremstyle{remark}

\newcommand{\R}{\mathbb{R}}
\newcommand{\C}{\mathbb{C}}
\newcommand{\Z}{\mathbb{Z}}

\DeclareMathOperator{\tr}{tr}

\DeclareMathOperator{\diag}{diag}

\DeclarePairedDelimiter{\norm}{\lVert}{\rVert}

\title{Hidden zero-energy pairings in the Dirac--Coulomb problem with anomalous magnetic moment}

\author{Eric Ling\\
{\small Department of Mathematics, Florida State University}\\
{\small eling@fsu.edu}}
\date{\today}

\begin{document}

\maketitle

\begin{abstract}
   Thaller observed numerically that, for the Dirac--Coulomb operator with anomalous magnetic moment, certain energy eigenvalue curves with opposite spin-orbit quantum numbers meet at zero energy. He conjectured that the radial quantum numbers of the paired states differ by one. In this paper, we show that for each integer $\kappa \geq 1$ and each anomalous magnetic moment parameter $0 < \mu < 1/(2\kappa^2)$, the radial quantum numbers of paired states with spin-orbit quantum numbers $-\kappa$ and $+\kappa$ differ by $\kappa$.  More precisely, for every integer $n \geq 0$, there is a unique attractive Coulomb coupling $\gamma_n$ at which the state with spin-orbit quantum number $-\kappa$ and radial quantum number $n$ has zero energy. At this same coupling, its zero-energy partner has spin-orbit quantum number $+\kappa$ and radial quantum number $n+\kappa$. Thus the  shift is one for the crossings observed by Thaller and equals $\kappa$ in general.  The couplings satisfy $\gamma_n < -\kappa$ and decrease strictly to $-\infty$. The proof combines a Pr{\"u}fer-angle analysis with the construction of explicit matrix intertwiners whose action on winding numbers is determined in the strong-coupling limit. 
\end{abstract}

\tableofcontents

\newpage

\section{Introduction}

\subsection{Background and motivation}

The Dirac--Coulomb problem occupies a distinguished place in mathematical physics, both as a model for the relativistic hydrogen atom and as a source of remarkable mathematical structures. One particularly interesting feature of this problem is the degeneracy of energy eigenvalues associated with opposite spin-orbit quantum numbers. Indeed, in units $\hbar = c = m = 1$, the discrete energy eigenvalues of the classical Dirac--Coulomb Hamiltonian, for sufficiently small Coulomb coupling strengths,  are given by the celebrated Bohr--Sommerfeld fine-structure formula,
\begin{equation}\label{eq: coulomb spectra}
    E_{n,\kappa}(\gamma) = \left(1 + \frac{\gamma^2}{(n + \sqrt{\kappa^2 - \gamma^2})^2} \right)^{-1/2},
\end{equation}
where $\gamma < 0$ is the attractive Coulomb coupling constant, $\kappa$ is the nonzero integer-valued spin-orbit quantum number, and $n$ is the radial quantum number.  The dependence on $\kappa$ only through $\kappa^2$ gives rise, whenever both states exist, to the degeneracy 
\begin{equation}\label{eq: classical degeneracy}
    E_{n, -\kappa}(\gamma) = E_{n,+\kappa}(\gamma).
\end{equation}
This degeneracy is not accounted for by spherical symmetry, but rather reflects an additional symmetry of the Dirac--Coulomb Hamiltonian associated with the Biedenharn--Johnson--Lippmann operator. More broadly, the Dirac--Coulomb problem exhibits a rich mathematical structure that admits a formulation in terms of supersymmetric quantum mechanics; see, for instance, Sections 7.4.1-7.4.4 in Thaller's monograph \cite{Thaller}. 

The situation changes considerably when the anomalous magnetic 
moment of the electron is incorporated into the Dirac Hamiltonian 
through a Pauli term \cite{Pauli1941}. In 1948, Schwinger calculated the leading contribution to the electron's anomalous magnetic moment using quantum electrodynamics \cite{Schwinger1948}. He later shared the 1965 Nobel Prize in Physics with Tomonaga and Feynman for their fundamental work in quantum electrodynamics.  Although the corresponding interaction gives 
rise to a small correction to the energy spectrum in the 
weak-coupling regime, its mathematical consequences are 
substantial. In particular, the additional interaction is more 
singular at the origin than the Coulomb potential itself. 
As was first established by Behncke \cite{Behncke1980} and 
subsequently investigated by Gesztesy, Simon, and Thaller 
\cite{GesztesySimonThaller1985}, this interaction restores 
essential self-adjointness of the Dirac--Coulomb Hamiltonian 
for arbitrarily large Coulomb coupling strengths. Questions concerning the spectral 
stability of the Hamiltonian in the limit of vanishing anomalous 
magnetic moment were subsequently investigated by Kalf and 
Schmidt \cite{KalfSchmidt2004} and Schmidt \cite{Schmidt2006}.

While the inclusion of the anomalous magnetic moment generally breaks the degeneracy \eqref{eq: classical degeneracy}, a different pairing phenomenon emerges in the strong-coupling regime. In \cite{Thaller}, Thaller numerically investigated the dependence of the energy eigenvalues on the Coulomb coupling constant in the presence of an anomalous magnetic moment. His numerical results, illustrated in Figure 7.1 on page 219 of \cite{Thaller}, suggest that certain eigenvalue curves associated with opposite spin-orbit quantum numbers intersect at precisely zero energy. On the basis of these numerical observations, Thaller conjectured that the radial quantum numbers of the states paired at zero energy differ by one.

In this paper, we establish a general zero-energy pairing theorem. We show that the radial quantum numbers of the paired eigenfunctions differ by $|\kappa|$, confirming Thaller's conjecture for $|\kappa|=1$ and giving the corrected shift for $|\kappa| \geq 2$.



\newpage

\subsection{Setup and Thaller's conjecture}\label{sec: set up}


Following Section 4.6 in \cite{Thaller}, we consider an electron in an attractive Coulomb potential in Minkowski spacetime with its anomalous magnetic moment included through a Pauli term in the Dirac Hamiltonian. In units $\hbar = c = m = 1$, the standard separation-of-variables ansatz in spherical coordinates yields the following radial Dirac operator (see equation (7.167) in \cite{Thaller}): 
\begin{equation}
h_\kappa = \begin{pmatrix}
        1+\dfrac{\gamma}{r}
        &
        -\dfrac{d}{dr}+\dfrac{\kappa}{r} + \dfrac{\mu\gamma}{r^2}
        \\[2.5mm]
        \dfrac{d}{dr}+\dfrac{\kappa}{r} + \dfrac{\mu\gamma}{r^2}
        &
        -1+ \dfrac{\gamma}{r}
    \end{pmatrix}.
    \label{eq:radial-operator}
\end{equation}
Here, $\gamma < 0$ is the attractive Coulomb coupling constant. For a hydrogenic ion with nuclear charge number $Z$, one has $\gamma = -Z\alpha$, where $\alpha \approx 1/137$ is the fine-structure constant. The constant $\mu$ is the anomalous magnetic moment parameter. For an electron, quantum electrodynamics gives
\begin{equation}
    \mu = \frac{\alpha}{4\pi} + O(\alpha^2) \approx 0.00058,
\end{equation}
where the leading term is the one-loop contribution.  The nonzero integer $\kappa$ is an eigenvalue of (minus) the spin-orbit operator defined in equation (4.105) in \cite{Thaller}.

Fix $\mu > 0$ and $\gamma < 0$. We are interested in the eigenvalue problem
\begin{equation}\label{eq: eigenvalue}
    h_\kappa \psi = E \psi,
\end{equation}
for each nonzero integer $\kappa$. The radial Hilbert space and its norm are
\begin{equation}
L^2\big((0,\infty), dr; \C^2\big), \quad \psi(r) =  \begin{pmatrix}
        f(r)\\
        g(r)
    \end{pmatrix}, \quad \lVert\psi\rVert^2 = \int_0^\infty (|f|^2 + |g|^2) dr.
\end{equation}
From Section 5.3.2 in \cite{Thaller}, the operator $h_\kappa$ is essentially self-adjoint on $C^\infty_0\big((0,\infty); \mathbb{C}^2\big)$ for all nonzero integers $\kappa$ with essential spectrum $(-\infty, -1] \cup [1,\infty)$. This contrasts sharply with the Coulomb problem (i.e., $\mu = 0$), for which $h_\kappa$ is essentially self-adjoint only if $-\gamma \leq \sqrt{\kappa^2 - \tfrac{1}{4}}$ (see Section 4.6.6 in \cite{Thaller}). For $\kappa = \pm 1$, this reduces to $-\gamma \leq \sqrt{3}/2$. Thus, a nonvanishing anomalous magnetic moment has a regularizing effect, which is particularly relevant to this paper since the zero-energy
crossings shown in Figure 7.1 on page 219 of \cite{Thaller}
for $\mu=0.00058$ occur at coupling strengths
$-\gamma>\sqrt{3}/2$.

In the absence of an explicit formula for the discrete energy spectrum, it is necessary to introduce a suitable means of labeling the eigenfunctions. For this purpose, we adopt a geometric approach based on the angular variation of the radial eigenfunctions. 
As shown in Section~\ref{sec:preliminaries}, every eigenfunction with eigenvalue $E$ in the gap $(-1,1)$
is a complex constant times a real
eigenfunction $\psi(r)$, which can be written, via a Pr{\"u}fer transformation, as
\begin{equation}\label{eq: psi in R and phi}
    \psi(r)=R(r)
    \begin{pmatrix}
        \cos\phi(r)\\
        \sin\phi(r)
    \end{pmatrix},
    \qquad R(r)>0,
\end{equation}
with $\phi$ continuous. The limits of $\phi$ at the origin and infinity satisfy
\begin{equation}\label{eq: winding number def}
    \phi(\infty)-\phi(0)
    =-\frac12\arccos E-n\pi
\end{equation}
for some nonnegative integer $n$, which we call the \emph{winding number} of the eigenfunction. Evidently, the winding number is independent of the choice of lift of the angular coordinate. Moreover, as shown in Section~\ref{sec:preliminaries}, the ordering of the energy eigenvalues agrees with the ordering of their winding numbers for fixed $\kappa$. 

The use of Pr{\"u}fer angles and winding numbers to characterize discrete Dirac spectra has proven particularly fruitful in settings where explicit expressions for the eigenfunctions are unavailable \cite{DasguptaKhuranaTahvildarZadeh2026, KalfSchmidt2004, KKLS, Priya, zGKN, KiesslingTahvildarZadeh2015}. 

The winding number $n$ plays the role of the radial quantum number $n$ which appears in \eqref{eq: coulomb spectra} and labels the eigenfunctions of the Coulomb problem, see equation (7.139) in  \cite{Thaller}. This motivates interpreting the pairs $(n,\kappa)$ through the familiar atomic
spectroscopic notation described in Section 7.4.5 of
\cite{Thaller}. Specifically, define the principal quantum number $N$ via 
\begin{equation}\label{eq: principal quantum number}
    N = n + |\kappa|.
\end{equation}
Given a state in spectroscopic notation, $N \ell_j$, where $\ell$ and $j$ are the orbital and total angular momentum quantum numbers, the values of $n$ and $\kappa$ are obtained by equation \eqref{eq: principal quantum number} and the relation
\begin{equation}
\kappa=
\begin{cases}
\ell,&\text{ if } j = \ell - 1/2,\\
-\ell-1,&\text{ if } j = \ell + 1/2.
\end{cases}
\end{equation}
Table~\ref{tab:spectroscopic-indices} illustrates the correspondence
between spectroscopic notation and the pairs $(n,\kappa)$. 

\begin{table}[H]
    \centering
    \renewcommand{\arraystretch}{1.4}
    \begin{tabular}{cccc}
        \hline
        $N=1$ & $N=2$ & $N=3$ & $N=4$ \\
        \hline
        $1s_{1/2}:\ (0,-1)$
        & $2s_{1/2}:\ (1,-1)$
        & $3s_{1/2}:\ (2,-1)$
        & $4s_{1/2}:\ (3,-1)$ \\

        & $2p_{1/2}:\ (1,+1)$
        & $3p_{1/2}:\ (2,+1)$
        & $4p_{1/2}:\ (3,+1)$ \\

        & $2p_{3/2}:\ (0,-2)$
        & $3p_{3/2}:\ (1,-2)$
        & $4p_{3/2}:\ (2,-2)$ \\

        & & $3d_{3/2}:\ (1,+2)$
        & $4d_{3/2}:\ (2,+2)$ \\

        & & $3d_{5/2}:\ (0,-3)$
        & $4d_{5/2}:\ (1,-3)$ \\

        & & & $4f_{5/2}:\ (1,+3)$ \\

        & & & $4f_{7/2}:\ (0,-4)$ \\
        \hline
    \end{tabular}
    \caption{\small{Hydrogenic spectroscopic states grouped by principal quantum
    number $N=n+|\kappa|$ with corresponding pair $(n,\kappa)$. Recall that $\ell = 0, 1, 2, 3, \dotsc$ corresponds to $s, p, d, f, \dotsc$ in spectroscopic notation.}}
    \label{tab:spectroscopic-indices}
\end{table}

With $\mu > 0$ held fixed, we write $E_{n,\kappa}(\gamma)$ for the energy eigenvalue of winding number $n$, whenever a corresponding eigenfunction exists. By Proposition \ref{prop: unique winding number}, this eigenvalue is unique for each such $\gamma$. Thus, for fixed $n$ and $\kappa$, the map $\gamma \mapsto E_{n,\kappa}(\gamma)$ is well defined.

We are now in a position to state Thaller's conjecture (slightly reworded):

\medskip

\noindent{\bf Thaller's conjecture \cite[page 219]{Thaller}:} \emph{If $\gamma_0$ is a zero of $E_{n,-\kappa}(\gamma)$ with $\kappa > 0$, then this curve is crossed at $\gamma_0$ by the curve $E_{n+1, +\kappa}(\gamma)$. Hence $E_{n,-\kappa}(\gamma_0) = E_{n+1, +\kappa}(\gamma_0) = 0$.}

\medskip

The conjecture was motivated by the numerical zero-energy crossings illustrated in Figure 7.1 on page 219 of \cite{Thaller}. The figure exhibits pairings of $Ns_{1/2}$ with $(N+1)p_{1/2}$ for $N = 1,2,3$, which correspond to $\kappa = \pm 1$. Thaller further conjectured that an analogous pairing occurs for higher values of $|\kappa|$, citing the pairing of $2p_{3/2}$ with $3d_{3/2}$ as an example. 

As we shall see, the numerical observations for $\kappa = \pm 1$ are manifestations of a more general pairing phenomenon. For higher values of $|\kappa|$, however, the shift in winding numbers is $|\kappa|$, rather than one. 

\subsection{Statement of the main result}

Our main result is the following.

\begin{theorem}\label{thm: ultra main}
    Fix an integer $\kappa \geq 1$. If  $0 < \mu < 1/(2\kappa^2)$, then for every integer $n \geq 0$, there exists a unique $\gamma_n \in (-\infty, 0)$ such that $E_{n,-\kappa}(\gamma_n) = 0$. Moreover,
    \begin{equation}\label{eq: in ultra main}
        E_{n,-\kappa}(\gamma_n) = E_{n + \kappa, \kappa}(\gamma_n) = 0.
    \end{equation}
Furthermore, $\dotsb < \gamma_2 < \gamma_1 < \gamma_0 < -\kappa$ with $\gamma_n \to -\infty$.
\end{theorem}

\medskip

\noindent A couple of remarks about the theorem: 

\begin{itemize}
\item[1.] In fact, the proof of Theorem \ref{thm: ultra main}
shows that $\gamma_n$ is the unique zero of
$E_{n+\kappa,\kappa}(\gamma)$ in $(-\infty,-\kappa]$.
However, our argument does not rule out additional zeros of $E_{n+\kappa,\kappa}(\gamma)$ 
in $(-\kappa,0)$.

\item[2.] At $\gamma = \gamma_n$,  Proposition~\ref{prop: unique winding number} implies that $n+\kappa$ is the unique winding number of a zero-energy eigenfunction of $h_{+\kappa}$. Thus, Thaller's predicted $n+1$ partner occurs precisely when $\kappa =1$.
\end{itemize}

\subsection{Numerical simulations}

\begin{figure}[htbp]
  \centering
  \includegraphics[width=1.0\linewidth]{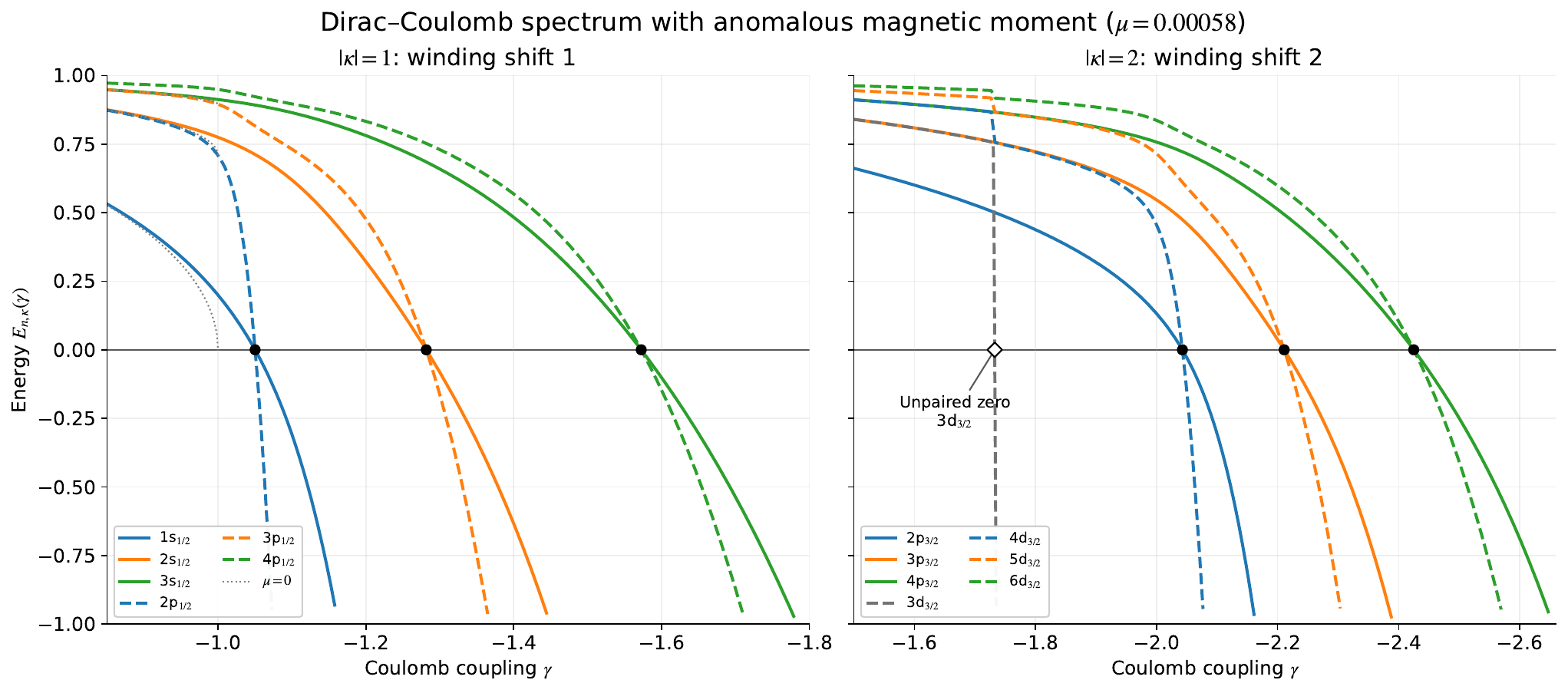}
  \caption{\small{Numerically computed energy eigenvalue curves for the Dirac–Coulomb operator with anomalous magnetic moment parameter $\mu=0.00058$. The left panel reproduces Thaller's zero-energy crossings for $\kappa=\pm 1$, while the right panel illustrates the corresponding crossings for $\kappa=\pm 2$. Solid and dashed curves correspond to negative and positive spin-orbit quantum numbers, respectively.}}
  \label{fig:my-plot}
\end{figure}

 To illustrate the conclusions of Theorem \ref{thm: ultra main}, we numerically compute several energy eigenvalue curves for $\kappa = \pm 1$ and $\kappa = \pm 2$, with the anomalous magnetic moment parameter fixed at $\mu = 0.00058$. The results are displayed in Figure \ref{fig:my-plot}.


 The numerical computation is based on a two-sided shooting method developed in Section \ref{sec: existence of E}. In particular, a fourth-order Runge-Kutta method was used to integrate the Pr{\"u}fer equation \eqref{eq: phi prime}. We emphasize that the numerical computation is independent of the analytical arguments used to establish the proof of Theorem \ref{thm: ultra main}.

The left panel of Figure \ref{fig:my-plot} reproduces the zero-energy crossings observed by Thaller for $\kappa = \pm 1$, while the right panel extends Thaller's numerical investigation to $\kappa = \pm 2$. In contrast to the $\kappa = \pm 1$ case, the winding numbers of the paired eigenfunctions for $\kappa = \pm 2$ now differ by two rather than one, in agreement with Theorem \ref{thm: ultra main}. Moreover, the paired crossings in both panels occur at coupling
strengths $\gamma < -|\kappa|$ and in the order predicted
by Theorem \ref{thm: ultra main}.

Figure \ref{fig:my-plot} also illustrates the appearance of an unpaired zero of the $3d_{3/2}$ eigenvalue curve, which is precisely the curve that Thaller conjectured would cross the $2p_{3/2}$ eigenvalue curve at zero energy. The presence of this unpaired zero is consistent with Theorem \ref{thm: ultra main}, which makes no assertion about the zeros of $E_{n,\kappa}(\gamma)$ for $0 \leq n < \kappa$. Indeed, the $3d_{3/2}$ state has winding number $n = 1$ and spin-orbit quantum number $\kappa = 2$. In Section \ref{sec: concluding remarks}, we track the Coulomb coupling at which the $3d_{3/2}$ state has zero energy as $\mu$ decreases. Our numerical results suggest that this coupling approaches Schmidt's exceptional value $-\sqrt{3}$ in the limit $\mu \to 0$ \cite{Schmidt2006}.

It is worth emphasizing the distinction between this pairing phenomenon and the classical degeneracy \eqref{eq: classical degeneracy} of the Bohr--Sommerfeld spectrum for the Dirac--Coulomb operator. In the classical problem, the degeneracy relates states with the same radial quantum number and opposite spin-orbit quantum numbers. In the presence of the anomalous magnetic moment, the pairing established here occurs at \emph{zero energy} and relates states with \emph{different} winding numbers. It is therefore natural to ask what mathematical structure accounts for this zero-energy pairing and why the winding numbers of the paired states differ by precisely $|\kappa|$.

\subsection{Main ideas of the proof}
The proof of Theorem \ref{thm: ultra main} combines asymptotic analysis, the construction of polynomial matrix intertwiners, and a topological argument. 

The central ingredient in establishing the zero-energy pairing is the construction of a matrix-valued function $T$ that intertwines the zero-energy radial systems associated with opposite spin-orbit quantum numbers. In Section \ref{sec: squ and wind number}, we find that the asymptotic behavior of the square-integrable solutions near the origin is 
\begin{equation}\label{eq: near origin intro}
    \psi_{\pm \kappa}(r) \sim r^{\mp \kappa}e^{\mu\gamma/r}\begin{pmatrix} 1\\0\end{pmatrix},
\end{equation}
which suggests seeking an intertwiner of the form 
\begin{equation}
    T(r) = \sum_{j = 0}^{2\kappa} \frac{C_j}{r^j}.
\end{equation}
In Section \ref{sec: construction of T}, we show that the coefficients of $T$ can be determined through a descending scheme and that, under the parameter restrictions $0 < \mu < \tfrac{1}{2\kappa^2}$ and $\gamma \leq-\kappa$, the resulting intertwiner has positive constant determinant and induces an isomorphism 
\begin{equation}
    T \colon \ker h_{-\kappa} \to \ker h_{+\kappa}.
\end{equation}

It remains to determine the effect of $T$ on the winding numbers of the eigenfunctions. A remarkable feature of the intertwiner is that, through a connection with the Chebyshev polynomials, its strong-coupling limit $\gamma \to -\infty$ admits the simple representation 
\begin{equation}
        \lim_{\gamma \to -\infty}T(r, \gamma) = B(r)^{2\kappa}, \qquad B(r) = \begin{pmatrix}
            \frac{2\mu}{r} &1
            \\[4pt]
            -1 &0
        \end{pmatrix}.
    \end{equation}
By lifting the induced action of $T$ on the unit circle to its universal covering space and suitably normalizing the lift at the origin, we show in Section \ref{sec: proof of Theorem 1.1} that the relevant angular displacement is independent of the Coulomb coupling throughout the range $\gamma < -\kappa$. It therefore suffices to compute the displacement in the strong-coupling limit $\gamma \to -\infty$, considerably simplifying the analysis. Since $B(\infty)$ represents a clockwise rotation by $\tfrac{\pi}{2}$, $2\kappa$ iterations of its lifted angular action yield an angular displacement of $-\kappa \pi$, giving precisely the desired shift in winding numbers.

\section{Winding numbers and existence of eigenvalues}\label{sec:preliminaries}

Here we collect some results on the eigenvalue problem \eqref{eq: eigenvalue}.
In Section \ref{sec: squ and wind number}, we show that the winding number $n$ in \eqref{eq: winding number def} is  well defined and that each energy eigenvalue corresponds to a unique winding number. In Section \ref{sec: existence of E}, we show, for each $E \in (-1,1)$ and integer $\kappa \geq 1$, the existence of an energy eigenfunction with energy $E_{n,-\kappa} (\gamma) = E$ for some suitably negative Coulomb coupling $\gamma$. In particular, at $E = 0$, this establishes the existence part of Theorem \ref{thm: ultra main}.

\subsection{Square-integrable solutions and the winding number}\label{sec: squ and wind number}

The following proposition shows that the winding number $n$ in \eqref{eq: winding number def} is well defined.

\begin{proposition}\label{prop: winding number}
Fix $\mu >0$, $\gamma < 0$, and a nonzero integer $\kappa$.
Let $\psi$ be a real
eigenfunction of \eqref{eq: eigenvalue} with $E\in(-1,1)$.
Then $\psi$ admits the representation
\eqref{eq: psi in R and phi} and there is a unique nonnegative integer
$n$ satisfying \eqref{eq: winding number def}, called the winding number of $\psi$.
\end{proposition}

The next proposition shows that an energy eigenvalue corresponds to a unique winding number. 

\begin{proposition}\label{prop: unique winding number}
Fix $\mu >0$, $\gamma < 0$, and a nonzero integer $\kappa$.
Let $\psi_1$ and $\psi_2$ be real eigenfunctions of $\eqref{eq: eigenvalue}$ with eigenvalues $E_1, E_2 \in (-1,1)$ and winding numbers $n_1, n_2$. Then
\begin{equation}
E_1<E_2 \quad\Longleftrightarrow\quad n_1<n_2.
\end{equation}
In particular, $E_1=E_2$ if and only if $n_1=n_2$.
\end{proposition}

If $\psi= u + iv$ is a complex eigenfunction of \eqref{eq: eigenvalue}, then linearity implies that $u$ and $v$ also solve \eqref{eq: eigenvalue} with the same energy. Therefore, assuming $u$ and $v$ are nonzero, Proposition \ref{prop: unique winding number} says that they each have the same winding number. Thus every complex eigenfunction has a well-defined winding number. 

The following lemma will be useful in our analysis. It is a special case of Theorem 8.1 on page 92 of \cite{Coddington-Levinson}. 

\begin{lemma}\label{lem: Coddington-Levinson}
Consider the smooth two-dimensional non-autonomous linear system
\begin{equation}\label{eq: u prime}
    u' = \left(A + \frac{B}{x} + Q(x) \right)u,
\end{equation}
where $A = \diag(a_1, a_2)$, $B = \diag (b_1, b_2)$ are real diagonal matrices and $Q(x) = O(x^{-2})$ as $x \to \infty$. If $a_1$ and $a_2$ are distinct, then the solution space admits a basis $u_1, u_2$ satisfying
\begin{equation}
 u_i(x) = e^{a_ix}x^{b_i} \big(e_i + o(1)\big) \quad \text{ as } \quad x \to \infty.
\end{equation}
\end{lemma}

We now prove Proposition \ref{prop: winding number}.

\medskip

\noindent\emph{Proof of Proposition \ref{prop: winding number}.}
Write $\psi = (f,g)$. The eigenvalue problem \eqref{eq: eigenvalue} is equivalent to 
\begin{equation}\label{eq: f and g eigenvalue}
    \begin{pmatrix}
        f'\\g'
    \end{pmatrix} =
\begin{pmatrix}
-W_\kappa & 1+E-\gamma/r\\
1-E+\gamma/r & W_\kappa
\end{pmatrix}
\begin{pmatrix}
    f\\g
\end{pmatrix},
\qquad
W_\kappa(r)=\frac{\kappa}{r}+\frac{\mu\gamma}{r^2}.
\end{equation}
If $f(r_0) = g(r_0) = 0$ at some $r_0$, then uniqueness of the initial-value problem implies that $f$ and $g$ are identically zero, in which case $\psi$ would not be an eigenfunction. Consequently, we can define 
\begin{equation}
    R(r) := \sqrt{f(r)^2 + g(r)^2} > 0.
\end{equation}
Since $(0,\infty)$ is simply connected, the map $\psi/ R \colon (0,\infty) \to S^1$ admits a continuous lift $\phi$ through the universal covering map $\R \to S^1$. Thus, we have the following Pr{\"u}fer transformation
\begin{equation}
\psi(r)= \begin{pmatrix}
        f(r)\\
        g(r)
    \end{pmatrix} =R(r)
\begin{pmatrix}\cos\phi(r)\\ \sin\phi(r)\end{pmatrix},
\end{equation}
where $R$ is uniquely determined and $\phi$ is unique up to addition of an integer multiple of $2\pi$. Next we examine the constraints square-integrability imposes on the solution space at the limits $r \to 0$ and $r \to \infty$. 

First consider the limit $r \to 0$. Set $x = 1/r$ and $y(x) = \psi(1/x)$. Then $r \to 0$ corresponds to $x \to \infty$. Equation \eqref{eq: f and g eigenvalue} is equivalent to 
\begin{equation}\label{eq: y prime}
y'=\left(D+\frac{A}{x}+\frac{B}{x^2}\right)y,
\end{equation}
where
\begin{equation}
    D = \begin{pmatrix} \mu \gamma & 0 \\ 0 & -\mu\gamma
    \end{pmatrix}, \quad
    A = \begin{pmatrix} \kappa &\gamma \\ -\gamma & -\kappa 
    \end{pmatrix}, \quad
    B = \begin{pmatrix}
        0 & -1 -E\\
        -1 + E &0
    \end{pmatrix}.
\end{equation}
Equation \eqref{eq: y prime} is not in the form of \eqref{eq: u prime} since $A$ is not diagonal. Consider the transformation $y \mapsto u$ via
\begin{equation}
    y = Tu = \left(I + \frac{S}{x} \right)u, \quad S = \begin{pmatrix}
        0 &-1/(2\mu) \\
        -1/(2\mu) & 0
    \end{pmatrix},
\end{equation}
which is invertible for large $x$. Then $u' = (T^{-1} y)' = T^{-1}y' + (T^{-1})'y$. Therefore,
\begin{align}
u' &= \left[T^{-1}\left(D + \frac{A}{x} + \frac{B}{x^2} \right)T - T^{-1}T' \right]u
\\
&= \left(D + \frac{A + [D,S]}{x} + O(x^{-2})\right)u
\\
&= \left[\begin{pmatrix}
    \mu\gamma + \kappa/x & 0 \\
    0 & -\mu\gamma -\kappa/x
\end{pmatrix} + O(x^{-2}) \right]u.
\end{align}
Lemma \ref{lem: Coddington-Levinson} gives two independent solutions $u_0 = e^{\mu\gamma x}x^\kappa\big(e_1 + o(1)\big)$ and $u_{\rm grow} = e^{-\mu\gamma x}x^{-\kappa}\big(e_2 + o(1)\big).$ Since $T(x) \to I$, the corresponding solutions $y = Tu$ have the same asymptotics. Therefore, in terms of $\psi$ and the variable $r$, these independent solutions correspond to 
\begin{equation}\label{eq: psi0}
    \psi_0 (r) = r^{-\kappa}e^{\mu\gamma/r}\big(e_1 + o(1)\big) \quad \text{ and } \quad \psi_{\rm grow} = r^\kappa e^{-\mu\gamma/r}\big(e_2 + o(1)\big).
\end{equation}
Since $\mu\gamma < 0$, only $\psi_0$ is square-integrable near $r = 0$. Consequently,
\begin{equation}
    \tan \phi(r) = \frac{g(r)}{f(r)} \to 0 \quad \text{ as } \quad r \to 0.
\end{equation}
It follows that $\phi(0) := \lim_{r \to 0} \phi(r)$ is an integer multiple of $\pi$. That is,
\begin{equation}\label{eq: phi 0 limit}
    \phi(0) = n_0\pi, \quad n_0 \in \Z.
\end{equation}

Next consider the limit $r \to \infty$. Rewrite equation \eqref{eq: f and g eigenvalue} as 
\begin{equation}\label{eq: psi ode}
    \psi' = \left(M_0 + \frac{M_1}{r} + \frac{M_2}{r^2} \right)\psi,
\end{equation}
where
\begin{equation}
M_0=
\begin{pmatrix}
0&1+E\\
1-E&0
\end{pmatrix},
\quad
M_1=
\begin{pmatrix}
-\kappa&-\gamma\\
\gamma&\kappa
\end{pmatrix},
\quad
M_2=
\begin{pmatrix}
-\mu\gamma&0\\
0&\mu\gamma
\end{pmatrix}.
\end{equation}
Diagonalizing $M_0$, take the eigenvectors $v_{\pm} = (\sqrt{1+E}, \pm\sqrt{1-E})^T$ and the $2\times 2$ matrix $P = (v_-, v_+)$. Then $P^{-1}M_0P = D = {\rm diag}( -\sqrt{1-E^2}, \sqrt{1-E^2})$. Setting $y = P^{-1}\psi$, equation \eqref{eq: psi ode} is equivalent to
\begin{equation}\label{eq: y prime 2}
y'
=\left(D+\frac{A}{r}+\frac{B}{r^2}\right)y,
\qquad
A=P^{-1}M_1P ,\quad B=P^{-1}M_2P.
\end{equation}
Calculating
\begin{equation}
    A = \frac{1}{\sqrt{1-E^2}}
\begin{pmatrix}
-E\gamma & -\kappa\sqrt{1-E^2}-\gamma\\
-\kappa\sqrt{1-E^2}+\gamma & E\gamma
\end{pmatrix}.
\end{equation}
Consequently, \eqref{eq: y prime 2} is not in the form of \eqref{eq: u prime}. Similar to above, consider the transformation
\begin{equation}
    y = Tu = \left(I + \frac{S}{r} \right)u, \quad S = \frac{1}{2\sqrt{1-E^2}}\begin{pmatrix}
        0 & - \kappa - \gamma/\sqrt{1-E^2}\\
        \kappa - \gamma/\sqrt{1-E^2} & 0
    \end{pmatrix}.
\end{equation}
Then \eqref{eq: y prime 2} is equivalent to 
\begin{equation}\label{eq: u prime 2}
u'=
\left[
\begin{pmatrix}
-\sqrt{1-E^2}&0\\0&\sqrt{1-E^2}
\end{pmatrix}
+\frac1r
\begin{pmatrix}
-\gamma E/\sqrt{1-E^2}&0\\0&\gamma E/\sqrt{1-E^2}
\end{pmatrix}
+O(r^{-2})
\right]u.
\end{equation}
Applying Lemma \ref{lem: Coddington-Levinson} to \eqref{eq: u prime 2} and converting back to $\psi$ gives two independent solutions, and only one of them is square-integrable in a neighborhood of $r = \infty$, 
\begin{equation}\label{eq: psi infinity}
    \psi_\infty(r) = e^{-r\sqrt{1-E^2}}r^{-\gamma E/\sqrt{1-E^2}}\left[\begin{pmatrix}
        \sqrt{1+E} \\
        -\sqrt{1-E}
    \end{pmatrix} + o(1)\right].
\end{equation}
Therefore, the limit $\phi(\infty) = \lim_{r \to \infty}\phi(r)$ exists and
\begin{equation}\label{eq: phi infty limit}
    \phi(\infty) = \arctan\left(-\frac{\sqrt{1-E}}{\sqrt{1+E}}\right) +n_\infty\pi = -\frac{1}{2}\arccos E + n_\infty\pi, \quad n_\infty \in \Z.
\end{equation}
The winding number $n$ is then defined as 
\begin{equation}\label{eq: wind number in proof}
    \phi(\infty) - \phi(0) = -\frac{1}{2}\arccos E - n\pi, \quad n := n_0 - n_\infty \in \Z.
\end{equation}
Although $n_0$ and $n_\infty$ depend on the choice of lift, their difference $n$ is independent of it and hence well defined. 

Next, we show that the winding number $n$ is nonnegative. Differentiating $f = R \cos \phi$ and $g = R \sin \phi$ gives $\phi' = (fg'-gf')/R^2$. 
Using \eqref{eq: f and g eigenvalue} along with some trigonometric identities, we obtain
\begin{equation}\label{eq: phi prime}
    \phi' = \cos(2\phi) + W_\kappa \sin(2\phi) + \gamma/r - E.
\end{equation}
Without loss of generality, assume $\phi(0) = 0$. Equation \eqref{eq: phi prime} shows that if $\phi = \pi/2$, then $\phi' = -1 + \gamma/r - E < 0$. Thus, the line $\phi = \pi/2$ is a barrier for the differential equation in the $(r, \phi)$-plane: solutions cannot cross it from below as $r$ increases. Since we chose $\phi(0) = 0$, the barrier implies $\phi(r) < \pi/2$ for all $0 < r< \infty$ and hence \begin{equation}\label{eq: phi barrier consequence}
\phi(\infty) \leq \frac{\pi}{2}.
\end{equation}
However, if $n \leq -1$, then, since $0 < \arccos E < \pi$, 
\begin{equation}
    \phi(\infty) = -\frac{1}{2}\arccos E -n\pi \geq -\frac{1}{2}\arccos E + \pi > \frac{\pi}{2},
\end{equation}
which contradicts \eqref{eq: phi barrier consequence}.
\qed

\medskip

\noindent\emph{Remark.} In fact, the existence of the non-square-integrable solutions in the proof of Proposition \ref{prop: winding number} provides a proof of the regularizing effect mentioned in Section \ref{sec: set up}. Indeed, by Theorem 4.16 in \cite{Thaller}, the growing solutions near $r = 0$ establish essential self-adjointness of $h_\kappa$. 

\medskip

We now prove Proposition \ref{prop: unique winding number}.

\medskip

\noindent\emph{Proof of Proposition \ref{prop: unique winding number}.}
Let $\psi_1$ and $\psi_2$ be two real eigenfunctions with angular coordinates $\phi_1$ and $\phi_2$ and assume, without loss of generality, the $r \to 0$ limits are both $\phi_1(0) = \phi_2(0) = 0$. Let $E_1$ and $E_2$ be the corresponding energies. Define
\begin{equation}
    \delta = \phi_2 - \phi_1.
\end{equation}
Then \eqref{eq: phi prime} gives
\begin{equation}
    \delta'(r) = a(r)\delta(r) - (E_2 - E_1),
\end{equation}
where, by the fundamental theorem of calculus,
\begin{equation}\label{eq: a(r)}
    a(r) = 2\int_0^1\bigg[-\sin\big(2(\phi_1 + t\delta)\big) + W_\kappa(r)\cos\big(2(\phi_1 + t\delta)\big) \bigg]dt.
\end{equation}
For $\varepsilon > 0$, we have, via an integrating factor, 
\begin{equation}\label{eq: integ factor}
    \delta(r) = e^{\int_\varepsilon^ra(t)dt}\delta(\varepsilon) - (E_2 - E_1) \int_\varepsilon^r e^{\int_s^ra(t)dt}ds.
\end{equation}
Taking the limit $r \to 0$ in \eqref{eq: a(r)}, we have $r^2a(r) \to 2\mu\gamma < 0$. Therefore there is a $c > 0$ such that $a(r) \leq -c/r^2$ for sufficiently small $r$. Thus the first term on the right-hand side of \eqref{eq: integ factor} tends to $0$ as $\varepsilon \to 0$, giving
\begin{equation}\label{eq: delta}
    \delta(r) = -(E_2 - E_1)\int_0^r e^{\int_s^r a(t) dt}ds.
\end{equation}

If $E_1 < E_2$, then $\delta(r) < 0$ for all $r > 0$. Taking the limit at infinity, we obtain from \eqref{eq: wind number in proof}
\begin{equation}
    0 \geq \phi_2(\infty) - \phi_1(\infty) = -\frac{1}{2}(\arccos E_2 - \arccos E_1) - (n_2 - n_1)\pi.
\end{equation}
Since $\arccos$ is strictly decreasing, we have $n_1 < n_2$. Conversely, suppose $n_1 < n_2$. The above argument shows that $E_2 < E_1$ would lead to a contradiction. Therefore $E_1 \leq E_2$. If equality held, then $\delta(r) = 0$ identically by \eqref{eq: delta} which implies $0 = \delta(\infty) = -(n_2-n_1)\pi$, hence $n_2 = n_1$. Thus, we must have $E_1 < E_2$.  
\qed

\medskip

\subsection{Existence of energy eigenvalues for negative $\kappa$}\label{sec: existence of E}

The next theorem establishes existence of energy eigenvalues at a suitable negative Coulomb coupling.

\begin{theorem}\label{thm: main 3}
Fix $\mu > 0$ and integers $n  \geq 0$ and $\kappa \geq 1$. For every $E \in (-1, 1)$,
\begin{itemize}
\item[(1)] there is a $\gamma_n < -\kappa \sqrt{1-E^2}$ such that $E_{n,-\kappa}(\gamma_n) = E$,
\item[(2)] $E$ is not an eigenvalue of $h_{-\kappa}$ for any $-\kappa\sqrt{1-E^2} \leq \gamma < 0$.
\end{itemize} 
Moreover, for (1), uniqueness of $\gamma_n$ holds whenever $E \in (-1,0]$ or whenever $E \in (0,1)$ and $0 < \mu \leq \kappa + \tfrac{1}{2}$, in which case
\begin{equation}
   \dotsb < \gamma_2 < \gamma_1 < \gamma_0 < -\kappa\sqrt{1-E^2} \quad \text{ and } \quad \gamma_n \to -\infty.
\end{equation}
\end{theorem}

The proof of Theorem \ref{thm: main 3} is at the end of this section. It involves a shooting-method argument which we now set up.

Fix a nonzero integer $\kappa$ and assume $\gamma < 0$ and $\mu > 0$. Consider the ODE problem \eqref{eq: eigenvalue}, $h_\kappa \psi = E \psi$. From the proof of Proposition \ref{prop: winding number}, there are two distinguished nonzero solutions, see \eqref{eq: psi0} and \eqref{eq: psi infinity},
\begin{equation}
    \psi_0=R_0
    \begin{pmatrix}
        \cos\phi_0\\
        \sin\phi_0
    \end{pmatrix}
    \quad \text{ and } \quad
    \psi_\infty=R_\infty
    \begin{pmatrix}
        \cos\phi_\infty\\
        \sin\phi_\infty
    \end{pmatrix},
\end{equation}
where $\psi_0$ is square-integrable near $r = 0$, but not necessarily near infinity, and $\psi_\infty$ is square-integrable near $r = \infty$, but not necessarily near zero.

A priori, $\phi_0(r)$ and $\phi_\infty(r)$ depend on $\kappa$, $\mu$, $E$, and $\gamma$. We imagine keeping the first three fixed while varying $\gamma$. When we want to highlight this dependence on $\gamma$, we will write
\begin{equation}
    \phi_0(r, \gamma) \quad \text{ and } \quad \phi_\infty(r, \gamma).
\end{equation}
We choose lifts so that the following limits hold (see \eqref{eq: phi 0 limit} and \eqref{eq: phi infty limit})
\begin{equation}\label{eq: phi_0 and phi_infty at endpoints}
    \phi_0(0, \gamma) = 0 \quad \text{ and } \quad \phi_\infty(\infty, \gamma) = -\frac{1}{2}\arccos E. 
\end{equation}
For any $0 < r <\infty$, define 
\begin{equation}\label{eq: d def}
    d_r(\gamma) = \phi_0(r, \gamma) - \phi_\infty(r, \gamma). 
\end{equation}
Energy eigenvalues can be characterized in terms of $d_r(\gamma)$ in the following way. 

\begin{proposition}\label{prop: inter med equivalence}
Fix $\gamma < 0$, $\mu > 0$, $E \in (-1,1)$, and a nonzero integer $\kappa$. For every integer $n \geq 0$, the following are equivalent. 
\begin{itemize}
    \item[(1)] There exists an $r > 0$ such that $d_r(\gamma) = -n\pi$.
    \item[(2)] $E$ is an eigenvalue of $h_\kappa$ with winding number $n$.
\end{itemize}
Moreover, if the first condition holds at one radius, then it holds at every radius.
\end{proposition}

\begin{proof}
    Both $\phi_0$ and $\phi_\infty$ solve the ODE \eqref{eq: phi prime}, which is $\pi$-periodic. Consequently, if $\phi_\infty$ solves \eqref{eq: phi prime}, then so does $\phi_\infty - n\pi$. 

    Assume condition (1) holds. Then there is some $r'$ such that $\phi_0(r') - \phi_\infty(r') = -n\pi$. By uniqueness of solutions to \eqref{eq: phi prime} with the same initial condition, it follows that equality holds for all $0 < r < \infty$. At $r'$, $\psi_0$ and $\psi_\infty$ are linearly dependent, i.e., there is a nonzero $c$ such that $\psi_0(r') = c \psi_\infty(r')$. By uniqueness of solutions to $h_\kappa \psi = E\psi$, it follows that $\psi_0(r) = c \psi_\infty(r)$ for all $r$. Thus $\psi_0$ is square-integrable and hence an eigenfunction with energy $E$. Since $\phi_0(\infty) = \phi_\infty(\infty) - n\pi$, its winding number is $n$ by definition.

    Conversely, suppose (2) holds with eigenfunction $\psi$. Since the spaces of solutions that are square-integrable near $r = 0$ and $r = \infty$ are each one-dimensional, $\psi = a\psi_0$ and $\psi = b\psi_\infty$ for some nonzero numbers $a,b$. Consequently, $\psi_0 = c \psi_\infty$ for some nonzero $c$. Therefore $\phi_0$ and $\phi_\infty$ differ by an integer multiple of $\pi$, say $\phi_0(r) - \phi_\infty(r) = k\pi$ for all $r > 0$. Taking the limit $r \to\infty$ and using the definition of the winding number, it follows that $k = -n$. 
\end{proof}

\begin{lemma}\label{lem: d is continuous}
    Fix $\mu > 0$, $E \in (-1,1)$, and a nonzero integer $\kappa$. For each $0 < r < \infty$, the function $d_r \colon (-\infty, 0) \to \R$ is a continuous function of $\gamma$.
\end{lemma}

The proof of Lemma \ref{lem: d is continuous} is deferred to Appendix \ref{appendix proof}.

\begin{proposition}\label{prop: inter med val 1}
    Fix $\mu > 0$, $E \in (-1,1)$, and an integer $\kappa \geq 1$.  For the operator $h_{-\kappa}$, if $-\kappa\sqrt{1-E^2}\leq \gamma < 0$, then  $d_r(\gamma) > 0$ for every $r > 0$.
\end{proposition}

\begin{proof}
Set $\alpha_E = -\tfrac{1}{2}\arccos E$. It suffices to show $\phi_\infty(r) < \alpha_E  < \phi_0(r)$ for all $0 < r < \infty$.

Recall from \eqref{eq: phi prime} that $\phi$ solves
\begin{equation}\label{eq: F(r,phi)}
    \phi' = F(r,\phi) := \cos(2\phi) + \left(-\frac{\kappa}{r} + \frac{\mu\gamma}{r^2} \right)\sin(2\phi) + \frac{\gamma}{r} - E.
\end{equation}
Since $\cos(2\alpha_E) = E$ and $\sin(2\alpha_E) = -\sqrt{1 - E^2}$, we obtain,
\begin{equation}
    F(r, \alpha_E) = \frac{\kappa\sqrt{1-E^2}+\gamma}{r} - \frac{\mu\gamma\sqrt{1-E^2}}{r^2} > 0 \quad \text { for }  -\kappa\sqrt{1-E^2}\leq \gamma < 0.
\end{equation}
Thus $\phi = \alpha_E$ is a barrier---solutions cannot cross it from above to below. Since $\phi_0(0) = 0 > \alpha_E$, it follows that $\phi_0(r) > \alpha_E$ for all $0 < r < \infty$.

To treat $\phi_\infty$, observe that
\begin{equation}
    \partial_\phi F(r,\phi) = -2\sin(2\phi) + 2\left(-\frac{\kappa}{r} + \frac{\mu\gamma}{r^2} \right)\cos(2\phi).
\end{equation}
Since $-2\sin(2\alpha_E) = 2\sqrt{1-E^2} > 0$, there exist $\varepsilon > 0$ and $R > 0$ such that 
\begin{equation}
    \partial_\phi F(r,\phi) > 0 \quad \text{ for } r \geq R, \quad \alpha_E \leq \phi \leq \alpha_E + \varepsilon.
\end{equation}
Consequently, $F(r,\phi) > 0$ throughout this region. Increasing $R$ if necessary, we also have $\phi_\infty(r) < \alpha_E + \varepsilon$ for all $r \geq R$. If there is some $r_0 \geq R$ such that $\phi_\infty(r_0) \geq \alpha_E$, then the barrier and this positivity of $F$ in this region contradict the limit $\phi_\infty(r) \to \alpha_E$ as $r \to \infty$. Therefore $\phi_\infty(r) < \alpha_E$ for sufficiently large $r$, and the barrier extends this inequality to all $0 < r < \infty$.
\end{proof}

\begin{proposition}\label{prop: inter med val 2}
    Fix $\mu > 0$, $E \in (-1,1)$, and a nonzero integer $\kappa$. For every $r > 2\mu$, we have $d_r(\gamma) \to -\infty$ as $\gamma \to -\infty$.
\end{proposition}

\begin{proof}
    Plugging $\phi = \pm \tfrac{\pi}{2}$ into \eqref{eq: phi prime}, we see that they are barriers, and hence the endpoint limits \eqref{eq: phi_0 and phi_infty at endpoints} imply
    \begin{equation}\label{eq: endpoint limits imply}
        \phi_0(r,\gamma) < \frac{\pi}{2}, \quad \phi_\infty(r,\gamma) > -\frac{\pi}{2} \quad \text{ for all } r>0 \text{ and } \gamma < 0.
    \end{equation}
    
For $r \geq 2\mu$, we have $1 + \tfrac{\mu}{r}\sin(2\phi) \geq \tfrac{1}{2}$ for all $\phi \in \R$. For these radial values, we estimate \eqref{eq: phi prime}
    \begin{equation}\label{eq: F estimate gamma}
        \phi'  \leq 1 - E +\frac{|\kappa|}{r} + \frac{\gamma}{2r}. 
    \end{equation}
Integrating \eqref{eq: F estimate gamma} from $2\mu$ to $r > 2\mu$ gives
\begin{equation}
    \phi_0(r,\gamma) - \phi_0(2\mu,\gamma) \leq (1-E)(r-2\mu) + |\kappa|\log\left(\frac{r}{2\mu}\right) + \frac{\gamma}{2}\log\left(\frac{r}{2\mu}\right).
\end{equation}
Therefore, for $r > 2\mu$, we have 
\begin{align}
    d_r(\gamma) &= \phi_0(r,\gamma) - \phi_\infty(r,\gamma)
    \\
    &\leq \big[\phi_0(2\mu,\gamma) - \phi_\infty(r,\gamma)\big] + (1-E)(r-2\mu) + |\kappa|\log\left(\frac{r}{2\mu}\right) + \frac{\gamma}{2}\log\left(\frac{r}{2\mu}\right).
\end{align}
The term in square brackets is bounded above by $\pi$ via \eqref{eq: endpoint limits imply}, and the remainder tends to $-\infty$ as $\gamma \to -\infty$.
\end{proof}

The following proposition establishes the uniqueness statement in Theorem \ref{thm: main 3}. 

\begin{proposition}\label{prop: monotonicity in gamma}
Fix $\mu > 0$, $E \in (-1,1)$, and an integer
$\kappa \geq 1$. Assume either $E \in (-1,0]$ or
$E \in (0,1)$ and $0 < \mu \leq \kappa + \tfrac{1}{2}$.
Then, for the operator $h_{-\kappa}$, the function
$d_\mu \colon (-\infty,0) \to \mathbb{R}$ is strictly increasing.
\end{proposition}

\begin{proof}
 Note that $d_\mu$ is simply the function $d_r$ at $r = \mu$. Fix $\gamma_1 < \gamma_2 < 0$. It suffices to establish 
 \begin{equation}\label{eq: phi 0 and phi infty inequalities}
     \phi_0(\mu, \gamma_1) < \phi_0(\mu, \gamma_2) \quad \text{ and } \quad \phi_\infty(\mu, \gamma_1) > \phi_\infty(\mu, \gamma_2).
 \end{equation}
 
We prove it for $\phi_0$ first, which is the harder case. Set $\phi_i(r) = \phi_0(r, \gamma_i)$. Define $\delta(r) = \phi_2(r) - \phi_1(r)$. As in \eqref{eq: F(r,phi)}, set $\phi' = F(r,\phi,\gamma)$. Then 
\begin{align}
    \delta'(r) &= F(r,\phi_2, \gamma_2) - F(r,\phi_1,\gamma_1) \notag
    \\
    &= \big[F(r,\phi_2,\gamma_2) - F(r,\phi_1,\gamma_2) \big] + \big[F(r,\phi_1,\gamma_2) - F(r,\phi_1,\gamma_1)\big] \notag
    \\
    &= a(r)\delta(r) + (\gamma_2 -\gamma_1)G(r,\phi_1), \label{eq: derivative of delta}
\end{align}
where
\begin{equation}\label{eq: a and G}
    a(r) = \int_0^1 \partial_\phi F\big(r,\phi_1(r) +t\delta(r),\gamma_2\big)dt\quad \text{ and } \quad G(r,\phi) = \frac{1}{r}\left(1 + \frac{\mu}{r}\sin(2\phi)\right).
\end{equation}
Therefore, using an integrating factor, 
\begin{equation}
    \delta(r) = e^{\int_\varepsilon^ra(t)dt }\delta(\varepsilon) + (\gamma_2 - \gamma_1)\int_\varepsilon^r e^{\int_s^r a(t)dt}G\big(s,\phi_1(s)\big)ds.
\end{equation}

 As in the proof of Proposition \ref{prop: unique winding number}, we have $r^2a(r) \to 2\mu\gamma_2 < 0$ as $r \to 0$. Hence, there is a $c > 0$ such that $a(r) \leq -c/r^2$ for sufficiently small $r$. Therefore, taking $\varepsilon \to 0$ above gives
 \begin{equation}\label{eq: delta epsilon to zero}
\delta(r) = (\gamma_2 - \gamma_1)\int_0^r e^{\int_s^r a(t)dt}G\big(s,\phi_1(s)\big)ds. 
 \end{equation}
The integral converges absolutely. Thus, our goal, $\delta(\mu) > 0$, holds provided $G\big(r,\phi_1(r)\big) > 0$ for $0 < r < \mu$. We show this next. 

It suffices to show 
\begin{equation}\label{eq: suffices sin phi 1}
1 + \frac{\mu}{r}\sin\big(2\phi_1(r)\big) > 0 \quad \text{ for } 0 < r < \mu.
\end{equation}
To do so, define $b(r) = -\tfrac{1}{2}\arcsin(\tfrac r\mu)$. Since $\sin(x)$ is strictly increasing on $(-\tfrac{\pi}{2}, 0)$ and nonnegative on $[0,\pi]$, the inequality \eqref{eq: suffices sin phi 1} follows from the chain of inequalities 
\begin{equation}\label{eq: three inequalities}
-\frac{\pi}{4} < b(r) < \phi_1(r) < \frac{\pi}{2}.
\end{equation}
The first inequality in \eqref{eq: three inequalities} is trivial, and the last inequality follows from \eqref{eq: endpoint limits imply}. It suffices to prove the middle inequality. Define $\delta_1(r) = \phi_1(r) - b(r)$. Then, similar to \eqref{eq: derivative of delta}, we have 
\begin{equation}
    \delta_1'(r) = a_1(r)\delta_1(r) + H(r),
\end{equation}
where
\begin{equation}
    a_1(r) = \int_0^1 \partial_\phi F\big(r, b(r) + t\delta_1(r), \gamma_1\big)dt \quad \text{ and } \quad H(r) = F\big(r,b(r),\gamma_1) - b'(r).
\end{equation}
Analogous to \eqref{eq: delta epsilon to zero}, we obtain
\begin{equation}
    \delta_1(r) = \int_0^r e^{\int_s^ra_1(t)dt}H(s)ds.
\end{equation}
A direct computation gives
\begin{equation}
    H(r) = \sqrt{1 - \frac{r^2}{\mu^2}} - E + \frac{\kappa}{\mu} + \frac{1}{2\sqrt{\mu^2 - r^2}}.
\end{equation}
Here is where our hypotheses on $E$ enter. If $E \leq 0$, then $H(r) > 0$. If $0 < E < 1$ and $\mu \leq \kappa + \tfrac{1}{2}$, then use $\mu > \sqrt{\mu^2 - r^2}$ to obtain $H(r) > 0$. Thus $\delta_1(r) > 0$ which establishes the middle inequality in \eqref{eq: three inequalities} and completes the proof of the left inequality in \eqref{eq: phi 0 and phi infty inequalities}.

The proof of the right inequality in \eqref{eq: phi 0 and phi infty inequalities} follows the same strategy but is easier. In this case, define $\phi_i(r) = \phi_\infty(r, \gamma_i)$ and $\delta = \phi_2 - \phi_1$ analogously. Then  \eqref{eq: derivative of delta} holds with $a$ and $G$ defined analogously as in \eqref{eq: a and G}. For $R > r$, we have
\begin{equation}
    \delta(r) = e^{-\int_r^Ra(t)dt }\delta(R) - (\gamma_2 - \gamma_1)\int_r^R e^{-\int_r^s a(t)dt}G\big(s,\phi_1(s)\big)ds.
\end{equation}
Since $\delta(r) \to 0$ and $a(r) \to 2\sqrt{1-E^2} > 0$ in the limit $r \to \infty$, the first term vanishes in the limit $R \to \infty$. The second integral converges absolutely. Thus, since $G(r,\phi) > 0$ for $r > \mu$, we conclude that $\delta(\mu) < 0$, completing the proof. 
\end{proof}

\medskip

\noindent\emph{Proof of Theorem \ref{thm: main 3}.}  For (1), Lemma \ref{lem: d is continuous} and Propositions \ref{prop: inter med val 1} and \ref{prop: inter med val 2} along with an application of the intermediate value theorem imply that for each $n \geq 0$ and $r > 2\mu$, there is a $\gamma_n < -\kappa\sqrt{1-E^2}$ such that $d_r(\gamma_n) = -n\pi$. Then Proposition \ref{prop: inter med equivalence} finishes the existence part of the proof. 
For (2), suppose that there existed an $E \in (-1,1)$ such that $E_{n,-\kappa}(\gamma) = E$ with $-\kappa\sqrt{1-E^2}\leq \gamma < 0$. Then Proposition \ref{prop: inter med val 1} implies $d_r(\gamma) > 0$ which contradicts (1) of Proposition \ref{prop: inter med equivalence}.

For the uniqueness statement, under the additional hypotheses of Proposition \ref{prop: monotonicity in gamma}, $d_\mu$ is strictly increasing. Hence $\gamma_n$ is unique. Moreover, since $d_\mu(\gamma_n) = -n\pi$, strict monotonicity implies $\gamma_{n+1} < \gamma_n$. Lastly, $\gamma_n \to -\infty$ for otherwise $d_\mu$ would tend to $-\infty$ at some finite $\gamma < 0$, contradicting its continuity.
\qed

\section{Proof of the main result}\label{sec: proof of main result}

\subsection{Construction of the intertwiner}\label{sec: construction of T}

In this section fix an integer $\kappa \geq 1$, and assume $\mu > 0$ and $\gamma < 0$. From \eqref{eq: f and g eigenvalue} the zero-energy eigenvalue problem, $h_{\pm \kappa} \psi = 0$, is equivalent to 
\begin{equation}\label{eq: M-kappa}
    \psi' = M_{\pm \kappa} \psi, \quad M_{\pm \kappa}(r) = \begin{pmatrix}
    \frac{\mp \kappa}{r} - \frac{\mu\gamma}{r^2} & 1 - \frac{\gamma}{r}
    \\[4pt]
    1+ \frac{\gamma}{r} & \frac{\pm \kappa}{r} + \frac{\mu\gamma}{r^2}
    \end{pmatrix}.
\end{equation}


 We seek an ``intertwiner'' map $T(r)$ such that $T\psi$ solves the $+\kappa$ system whenever $\psi$ solves the $-\kappa$ system. 
\begin{equation}\label{eq: pre intertwining equation}
    (T\psi)' = M_{+\kappa}(T\psi) \quad \text{whenever} \quad  \psi' = M_{-\kappa}\psi.
\end{equation}
Differentiating $T\psi$ gives the condition 
\begin{equation}\label{eq: intertwining equation}
    T' = M_{+\kappa}T - TM_{-\kappa}.
\end{equation}
The entries in $M_{\pm\kappa}$ are polynomials in $r^{-1}$, which suggest looking for $T$ of the same form. From \eqref{eq: psi0}, as $r \to 0$, the square-integrable solutions near the origin have leading factors $r^{+\kappa}e^{\mu\gamma/r}$ in the $-\kappa$ system and $r^{-\kappa}e^{\mu\gamma/r}$ in the $+\kappa$ system. Their ratio is $r^{-2\kappa}$, suggesting that a pole of order $2\kappa$ may suffice.
Therefore consider the following ansatz for $T$
 \begin{equation}\label{eq: initial ansatz}
 T(r) = \sum_{j = 0}^{2\kappa} \frac{C_j}{r^j}, 
 \end{equation}
 where the $C_j$ are constant real matrices. We aim to determine these matrices by the relation \eqref{eq: intertwining equation}.  

It is advantageous to work with the following basis for the space of real $2\times 2$ matrices,
\begin{equation}
    I = \begin{pmatrix}
        1 & 0
        \\
        0 & 1
    \end{pmatrix}, \quad X = \begin{pmatrix}
        0 & 1
        \\
        1 & 0
    \end{pmatrix}, \quad J = \begin{pmatrix}
        0 & -1
        \\
        1 & 0
    \end{pmatrix}, \quad Z = \begin{pmatrix}
        1 & 0
        \\
        0 & -1
    \end{pmatrix}.
\end{equation}
Rewrite the ansatz \eqref{eq: initial ansatz} as
\begin{equation}
    T = aI + bX + cJ + dZ
    = \begin{pmatrix}
        a + d & b-c
        \\
        b+c & a-d
    \end{pmatrix},
\end{equation}
where
\begin{equation}
    a(r) = \sum_{j = 0}^{2\kappa} \frac{a_j}{r^j}, \quad b(r) = \sum_{j = 0}^{2\kappa} \frac{b_j}{r^j}, \quad c(r) = \sum_{j = 0}^{2\kappa} \frac{c_j}{r^j}, \quad d(r) = \sum_{j = 0}^{2\kappa} \frac{d_j}{r^j}.
\end{equation}
We have
\begin{equation}
M_{\pm\kappa} = X + \frac{\gamma}{r}J \mp  \frac{\kappa}{r} Z - \frac{\mu\gamma }{r^2} Z,
\end{equation}
and therefore \eqref{eq: intertwining equation} is equivalent to
\begin{align}
    T' &= [X,T] + \frac{\gamma}{r}[J,T] - \frac{\kappa}{r}\{Z,T\}- \frac{\mu\gamma}{r^2}[Z,T] \label{eq: T prime commutation}
\\
&=-\frac{2\kappa}{r}d\,I
          + \left(\frac{2\gamma}{r}d + \frac{2\mu\gamma}{r^2}c\right)X
          + \left(2d + \frac{2\mu\gamma}{r^2}b\right)J
          + \left(2c - \frac{2\gamma}{r}b - \frac{2\kappa}{r}a\right)Z, \notag
\end{align}
where we used the relations $[X,J]= 2Z$, $[J,Z] = 2X$, $[X,Z] = 2J$, and $\{Z,T\}=2dI+2aZ$.

Thus, 
\begin{equation}\label{eq: a b c d prime}
    a' = -\frac{2\kappa}{r}d, \quad b'= \frac{2\gamma}{r}d + \frac{2\mu\gamma}{r^2}c, \quad c' = 2d + \frac{2\mu\gamma}{r^2}b, \quad d'= 2c - \frac{2\gamma}{r}b - \frac{2\kappa}{r}a. 
\end{equation}
Comparing the coefficients of $r^{-(j+1)}$ yields the following relations
\begin{align}
    -j a_j &= -2\kappa d_j \label{eq: relation 1}
    \\
    -jb_j &= 2\gamma d_j + 2\mu\gamma c_{j-1} \label{eq: relation 2}
    \\
    -jc_j &= 2d_{j+1} + 2\mu\gamma b_{j-1} \label{eq: relation 3}
    \\
    -jd_j &= 2c_{j+1} - 2\gamma b_j - 2\kappa a_j. \label{eq: relation 4}
\end{align}

From \eqref{eq: relation 1}, $d_j$ can always be determined by $a_j$.
We determine the other coefficients $a_j$, $b_j$, $c_j$ by descending induction. First, fix the normalization 
\begin{equation}\label{eq: normalization}
a_{2\kappa} = \frac{1}{2}(2\mu)^{2\kappa}.
\end{equation}
 Then  $j = 2\kappa +1$ in \eqref{eq: relation 2} and \eqref{eq: relation 3} give $c_{2\kappa} = 0$ and $b_{2\kappa} = 0$. Thus, all the coefficients at $j = 2\kappa$ are established. The $j = 2\kappa -1$ coefficients can be computed from the following steps:
\begin{itemize}
\item[(i)] $j = 2\kappa$ in \eqref{eq: relation 2} determines $c_{2\kappa -1}$. 
\item[(ii)] $j = 2\kappa$ in \eqref{eq: relation 3} determines $b_{2\kappa -1}$.
\item[(iii)] $j = 2\kappa -1$ in \eqref{eq: relation 4} determines $a_{2\kappa -1}$.
\end{itemize}
Repeating (i)-(iii) with each index decreased by $1$ determines all coefficients down to $j = 0$. Moreover,  
\begin{equation}\label{eq: parity rules}
   a_j = b_j = 0 \text{ for odd $j$}, \quad c_j = 0 \text{ for even $j$.} 
\end{equation}
Indeed, suppose $j$ is odd and $c_{j+1} = a_{j+2} = 0$, as holds initially for $j = 2\kappa - 1$. Then \eqref{eq: relation 3} at index $j + 1$ gives $b_j = 0$, so $a_j = 0$ by \eqref{eq: relation 4}. Equation \eqref{eq: relation 2} at index $j$ now gives $c_{j-1} = 0$. Thus the same hypothesis holds with $j$ replaced by $j-2$, proving the parity claim. 

This gives the following descending scheme for the coefficients: 

\medskip

\noindent \emph{Descending scheme:}
Start with $a_{2\kappa} = d_{2\kappa} = \tfrac{1}{2}(2\mu)^{2\kappa}$ and $b_{2\kappa} = 0$. Then, for $j = \kappa-1, \dotsc, 0$, 
\begin{align}
    a_{2j} &= \frac{(j+1)}{2\mu^2}\frac{\kappa}{\kappa^2 - j^2} \left[(2j + 1 + 2\mu)\frac{b_{2j+2}}{-\gamma} - (2j + 1) \frac{a_{2j + 2}}{\kappa} \right] \label{eq: a2j}
    \\
    b_{2j} &= \frac{j + 1}{-2\mu^2\gamma}\left[(2j+1)\frac{b_{2j+2}}{-\gamma} - (2j + 1 - 2\mu)\frac{a_{2j+2}}{\kappa} \right] \label{eq: b2j}
    \\
    c_{2j+1} &= \frac{j+1}{\mu}\left(\frac{b_{2j + 2}}{-\gamma} - \frac{a_{2j+2}}{\kappa} \right) \label{eq: c2j1}
    \\
    d_{2j} &= \frac{j}{\kappa} a_{2j}. \label{eq: d2j}
\end{align}

\noindent Some examples:

\begin{itemize}
\item[$\bullet$] For $\kappa = 1$, the descending scheme produces 
\begin{equation}
    T(r) = \left(-1 + \frac{2\mu^2}{r^2}\right)I + \frac{1-2\mu}{\gamma}X -\frac{2\mu}{r}J + \frac{2\mu^2}{r^2}Z.
\end{equation}

\item[$\bullet$] For $\kappa = 2$, the descending scheme produces
\begin{align}
    T(r) &= \left(1 + \frac{(2\mu + 1)(2\mu-3)}{\gamma^2} - \frac{8\mu^2}{r^2} + \frac{8\mu^4}{r^4} \right)I \notag
    \\
    &\quad \quad+ \left(\frac{2(2\mu-1)}{\gamma} + \frac{2(3-2\mu)}{\gamma^3} + \frac{4\mu^2(3-2\mu)}{\gamma r^2} \right)X \notag
    \\
    &\quad \quad + \left(\frac{4\mu(\gamma^2 + 2\mu - 3)}{\gamma^2r} - \frac{8\mu^3}{r^3} \right)J \notag
    \\
    &\quad \quad + \left(-\frac{4\mu^2}{r^2} + \frac{8\mu^4}{r^4} \right)Z.
\end{align}
 \end{itemize}
In both cases, one can verify the intertwining equation \eqref{eq: intertwining equation} by direct substitution.

\begin{proposition}\label{prop: intertwiner}
Fix an integer $\kappa \geq 1$. Assume $0 < \mu < 1/(2\kappa^2)$ and $\gamma \leq -\kappa$. Let $T$ be the intertwiner constructed by the descending scheme \eqref{eq: a2j}-\eqref{eq: d2j}. Then $T$ is a linear isomorphism from $\ker h_{-\kappa}$ onto $\ker h_{+\kappa}$. Moreover, $\det T(r)$ is a positive constant independent of $r$.   
\end{proposition}

\begin{proof}
Although not needed for the proof, we remark that, by the proof of Proposition \ref{prop: winding number}, each of $\ker h_{-\kappa}$ and $\ker h_{+\kappa}$ has dimension at most one. 

We first show that $T$ maps $\ker h_{-\kappa}$ injectively into $\ker h_{+\kappa}$ and then use $T^{-1}$ to prove surjectivity.

Fix $\psi \in \ker h_{-\kappa}$. By construction, $T$ satisfies
\eqref{eq: intertwining equation}, so \eqref{eq: pre intertwining equation}
implies that $T\psi$ solves the zero-energy $+\kappa$ system. By \eqref{eq: psi0},
$\psi$ decays exponentially in $1/r$ as $r \to 0$, while $T$ grows at
most polynomially in $1/r$. Thus $T\psi$ is square-integrable near the
origin. It is also square-integrable near infinity since $T$ is bounded
there. Hence $T\psi \in \ker h_{+\kappa}$.

Now we establish $T$ is injective by showing $\det T(r)$ is a positive constant. Using \eqref{eq: intertwining equation}, we have
\begin{equation}\label{eq: det T prime}
(\det T)' = \tr\big(\text{adj}(T)T'\big) 
= \det T (\tr M_{+\kappa} - \tr M_{-\kappa} ) =0,
\end{equation}
where the last equality follows since $M_{\pm \kappa}$ are traceless. Thus, $\det T$ is constant. In the limit $r \to \infty$, we have $T(\infty) = a_0I + b_0 X$.  Therefore $\det T = a_0^2 - b_0^2$. We show by induction that the bounds on $\mu$ and $\gamma$ imply $|a_0| > |b_0|$. From \eqref{eq: parity rules}, we can focus solely on the even coefficients. For each integer $0 \leq j \leq \kappa -1$, we establish
\begin{equation}\label{eq: induction hypothesis}
    0 \leq \frac{b_{2j+2}}{a_{2j+2}} \leq D_{j+1} \quad \Longrightarrow \quad 0 < \frac{b_{2j}}{a_{2j}} < D_j, \quad \text{ where } \quad D_j :=  \frac{\kappa^2 - j^2}{-\gamma \kappa}.
\end{equation}
The hypothesis in \eqref{eq: induction hypothesis} holds initially for $j = \kappa - 1$ since $a_{2\kappa} \neq 0 = b_{2\kappa} = D_{\kappa}.$ To prove \eqref{eq: induction hypothesis}, assume the hypothesis holds for some $0 \leq j \leq \kappa -1$. Then, using $\gamma \leq -\kappa$, we have
\begin{equation}\label{eq: x introduce}
    0 \leq x \leq \frac{\kappa D_{j+1}}{-\gamma} \leq 1-\frac{(j+1)^2}{\kappa^2}, \quad \text{ where } \quad x:= \frac{\kappa}{-\gamma}\frac{b_{2j+2}}{a_{2j+2}}.
\end{equation}
Then \eqref{eq: c2j1} gives
\begin{equation}\label{eq: c 2j+1}
    c_{2j+1} = \frac{j+1}{\mu}\left(\frac{b_{2j+2}}{-\gamma} - \frac{a_{2j+2}}{\kappa} \right) = \frac{j+1}{\mu}\frac{a_{2j+2}}{\kappa}(x-1).
\end{equation}
Thus, since $x - 1 < 0$ from \eqref{eq: x introduce}, $c_{2j+1}$ and $a_{2j+2}$ have opposite signs. Next, use \eqref{eq: b2j}  to obtain
\begin{equation}\label{eq: b 2j}
    -2\mu\gamma b_{2j} = \frac{j+1}{\mu\kappa}a_{2j+2}\big[(2j+1)(x-1) + 2\mu \big].
\end{equation}
Since $0 < \mu < 1/(2\kappa^2)$, the bracket term is negative,
\begin{equation}
    (2j+1)(x-1) + 2\mu < -\frac{(2j+1)(j+1)^2}{\kappa^2} + \frac{1}{\kappa^2} \leq 0.
\end{equation}
Therefore, $b_{2j}$ and $c_{2j+1}$ have the same sign. Multiplying \eqref{eq: a2j} by $D_j$ and subtracting \eqref{eq: b2j}, we obtain, using \eqref{eq: c2j1},
\begin{equation}\label{eq: a 2j}
    D_ja_{2j} = \frac{c_{2j+1}}{-\gamma} + b_{2j}.
\end{equation}
Since $a_{2j+2} \neq 0$, \eqref{eq: b 2j} implies $b_{2j} \neq 0$. Therefore \eqref{eq: a 2j} implies $a_{2j} \neq 0$ and has the same sign as $b_{2j}$ and $c_{2j + 1}$. Hence, $0 < b_{2j}/a_{2j} < D_j$, proving \eqref{eq: induction hypothesis}. Therefore $0 < b_0/a_0 < D_0 = \kappa/(-\gamma) \leq 1$. Thus $|a_0| > |b_0|$ which proves $\det T > 0$. 

Lastly, we establish surjectivity. Since $\det T$ is a nonzero constant, $T^{-1} = \text{adj}(T)/\det T$ is bounded near infinity and grows at most polynomially in $1/r$ near the origin. Differentiating $T^{-1}T = I$ and using \eqref{eq: intertwining equation} shows that $T^{-1}$ maps solutions of the zero-energy $+\kappa$ system to solutions of the zero-energy  $-\kappa$ system. For every $\varphi \in \ker h_{+\kappa}$, the same endpoint estimates used above show that $T^{-1}\varphi$ is square-integrable. Hence $T^{-1}\varphi \in \ker h_{-\kappa}$, proving surjectivity. 
\end{proof}

\subsection{Proof of Theorem \ref{thm: ultra main}}\label{sec: proof of Theorem 1.1}

 The following lemma will be used in the proof of Theorem \ref{thm: ultra main}.

\begin{lemma}\label{lem: T as gamma to -infty}
    Fix an integer $\kappa \geq 1$ and assume $\mu > 0$. Let $T(r, \gamma)$ be the intertwiner constructed by the descending scheme \eqref{eq: a2j}-\eqref{eq: d2j}. Then
    \begin{equation}
        \lim_{\gamma \to -\infty}T(r, \gamma) = B(r)^{2\kappa}, \qquad B(r) = \begin{pmatrix}
            \frac{2\mu}{r} &1
            \\[4pt]
            -1 &0
        \end{pmatrix}.
    \end{equation}
\end{lemma}

The proof of Lemma \ref{lem: T as gamma to -infty} is deferred to Appendix \ref{sec: proof of T to -infty}.

\begin{proof}[Proof of Theorem \ref{thm: ultra main}.] By Theorem \ref{thm: main 3}, for every integer $n \geq 0$, there exists
a unique $\gamma_n \in (-\infty,0)$ such that
$E_{n,-\kappa}(\gamma_n)=0$. Moreover,
$\dotsb < \gamma_2 < \gamma_1 < \gamma_0 < -\kappa$
with $\gamma_n \to -\infty$.

It remains to establish the zero-energy pairing. Suppose $\psi$ is a real zero-energy eigenfunction of $h_{-\kappa}$ with winding number $n$. 
 Write 
\begin{equation}\label{eq: psi(r) in thm 1}
    \psi(r) = R(r)\begin{pmatrix}
        \cos \phi(r) 
        \\
        \sin \phi(r)
    \end{pmatrix}.
\end{equation}
After replacing $\psi$ by $-\psi$, if necessary, choose the lift of $\phi$ so that its limits satisfy
\begin{equation}\label{eq: limits of phi(r) in thm 1}
   \phi(0) = 0 \quad \text{ and } \quad \phi(\infty) = -\tfrac{\pi}{4} - n\pi,
\end{equation}
where $n$ is its winding number.
By Proposition \ref{prop: intertwiner}, $\widetilde{\psi}= T\psi$ is a real zero-energy eigenfunction of $h_{+\kappa}$, where $T$ is the intertwiner constructed from the descending scheme \eqref{eq: a2j}-\eqref{eq: d2j}. Write
\begin{equation}\label{eq: psi tilde intro}
    \widetilde{\psi}(r) = \widetilde{R}(r)\begin{pmatrix}
        \cos \widetilde\phi(r) 
        \\
        \sin \widetilde\phi(r)
    \end{pmatrix}.
\end{equation}
Its winding number $\widetilde{n}$ is given by
\begin{equation}\label{eq: n tilde intro}
    \widetilde{\phi}(\infty) - \widetilde{\phi}(0) = -\tfrac{\pi}{4} - \widetilde{n}\pi.
\end{equation}
The goal is to show $\widetilde{n} = n + \kappa$. To do this, we must investigate the effect of $T$ on $\phi(r)$. Therefore we first collect some general properties on how $T$ acts on the unit circle $S^1$.

Consider the continuous map 
\begin{equation}\label{eq: F def}
    F\colon D \to S^1, \quad D :=  (0,\infty] \times [-\infty, -\kappa] \times \R, \quad F(r, \gamma,\phi) = \frac{T(r, \gamma) e^{i\phi}}{\lvert T(r, \gamma) e^{i\phi}\rvert}.
\end{equation}
(Here we have identified $\R^2$ with $\C$ via $(x,y) \mapsto x + iy$. The expression $T(r)e^{i\phi}$ is simply the matrix product $T(r)(\cos \phi, \, \sin \phi)^T$ under this identification.) Some justification is needed for including the endpoints $\gamma = -\infty$ and $r = \infty$ in the domain $D$. Each entry of $T(r, \gamma)$ is a polynomial in $1/r$ whose coefficients extend continuously to $\gamma = -\infty$ by Lemma \ref{lem: T as gamma to -infty}. Thus $T$ extends continuously to the whole domain. For finite $\gamma$, Proposition \ref{prop: intertwiner} shows that $\det T(r, \gamma)$ is positive and independent of $r$. At $\gamma = -\infty$, the limiting matrix $B(r)^{2\kappa}$ has determinant one. Hence the denominator in \eqref{eq: F def} is nonzero throughout the whole domain $D$.

Since the domain $D$ is simply connected, $F$ admits a lift $\theta \colon D \to \R$ through the universal covering map $\R \to S^1$. Therefore
\begin{equation}
    e^{i\theta(r, \gamma,\phi)} = \frac{T(r, \gamma)e^{i\phi}}{\lvert T(r, \gamma) e^{i\phi}\rvert}.
\end{equation}
The function $\theta$ is unique up to an integer multiple of $2\pi$.  

For all points in the domain $D$, we claim
\begin{equation}\label{eq: shift in theta}
    \theta(r, \gamma,\phi + \pi) - \theta(r, \gamma,\phi) = \pi.
\end{equation}
Indeed, recognize that $F(r, \gamma, \phi + \pi) = - F(r, \gamma, \phi)$. Hence the continuous function 
\begin{equation}\label{eq: almost shift}
    \theta(r, \gamma, \phi + \pi) - \theta(r, \gamma, \phi)
\end{equation}
takes values in $\pi + 2\pi \Z$ and is therefore constant on $D$. At $r = \infty$ and $\gamma = -\infty$,  Lemma \ref{lem: T as gamma to -infty} gives $T = (-J)^{2\kappa} = (-1)^\kappa I$, so $\theta(\infty, -\infty, \phi) = \phi + k\pi$ for some integer $k$, which, after plugging into \eqref{eq: almost shift}, gives  \eqref{eq: shift in theta}.

Now we fix the lift additive constant in $\theta$. Recognize that
\begin{equation}
    \lim_{r \to 0}r^{2\kappa}T(r, \gamma) = (2\mu)^{2\kappa}\begin{pmatrix}
        1 & 0 \\
        0 & 0
    \end{pmatrix}.
\end{equation}
The convergence is uniform in $\gamma \in [-\infty, -\kappa]$. Consequently, for $r$ sufficiently small and $\phi$ sufficiently close to zero, $T(r, \gamma)e^{i\phi}$ lies in the open right half-plane; choose the lift so that $\theta$ agrees with its principal argument. With this choice, 
\begin{equation}\label{eq: theta limit to zero}
    \lim_{(r,\phi) \to (0,0)} \theta(r, \gamma, \phi) = 0.
\end{equation}

Next, motivated by \eqref{eq: limits of phi(r) in thm 1}, we want to calculate the effect of $T$ at $r = \infty$ when $\phi = -\tfrac{\pi}{4}$. Since $T(\infty, \gamma) = a_0 I + b_0 X$ and $Xe^{-i\pi/4} = - e^{-i\pi/4}$, the line spanned by $e^{-i\pi/4}$ is invariant under $T(\infty,\gamma)$. Hence, 
\begin{equation}
    \theta\left(\infty, \gamma, -\tfrac{\pi}{4} \right) \in -\tfrac{\pi}{4} + \pi \Z.
\end{equation}
The left side is continuous in $\gamma$, so it is constant on $[-\infty, -\kappa]$. Therefore it suffices to evaluate it at $\gamma = -\infty$. (Note that $\phi = -\tfrac{\pi}{4}$, a consequence of $E = 0$, is crucial here.)

To calculate $\theta(\infty, -\infty, -\tfrac{\pi}{4})$, introduce $\beta(r,\phi)$ via
\begin{equation}\label{eq: beta and lift}
e^{i\beta(r,\phi)} = \frac{B(r)e^{i\phi}}{|B(r)e^{i\phi}|} \quad \text{ with lift determined by } \quad \beta(r,0) = -\arctan\left(\frac{r}{2\mu} \right). 
\end{equation}
Note that 
\begin{equation}\label{eq: beta r phi goes to (0,0)}
    \beta(r,\phi) \to 0 \qquad \text{ as } \qquad (r,\phi) \to (0,0),
\end{equation}
since
\begin{equation}
    rB(r)e^{i\phi} = \begin{pmatrix}
        2\mu \cos \phi + r \sin \phi\\
        -r\cos\phi
    \end{pmatrix}
    \to \begin{pmatrix}
        2\mu 
        \\
        0
    \end{pmatrix}
    \qquad \text{ as } \qquad (r,\phi) \to (0,0). 
\end{equation}
Moreover, $B(\infty) = - J$ is a clockwise rotation by $\tfrac{\pi}{2}$, and $\beta(\infty, 0) = -\tfrac{\pi}{2}$. Thus,
\begin{equation}\label{eq: beta at infinity}
    \beta(\infty, \phi) = \phi - \tfrac{\pi}{2}.
\end{equation}
Now define
\begin{equation}
    \alpha_0(r,\phi) = \phi \quad \text{ and } \quad \alpha_j(r,\phi) = \beta\big(r, \alpha_{j-1}(r,\phi)\big) \quad \text{ for } \quad j = 1, \dotsc, 2\kappa.
\end{equation}
Therefore, for each $j$, 
\begin{equation}
    e^{i\alpha_j(r,\phi)} = \frac{B(r)^je^{i\phi}}{|B(r)^je^{i\phi}|} \quad \text{ with lift fixed by \eqref{eq: beta and lift}.}
\end{equation}
In particular, $e^{i\alpha_{2\kappa}(r,\phi)} = e^{i\theta( r,-\infty, \phi)}$, so $\alpha_{2\kappa}(r,\phi) - \theta(r,-\infty, \phi) = 2\pi k$ for some integer $k$. To see that $k = 0$, recognize that the difference is a continuous function in $r$ and $\phi$ taking discrete values, so it is independent of $r$ and $\phi$. At $\phi = 0$, clearly $\alpha_0 = 0$. Assume $\alpha_{j-1}(r,0) \to 0$ as $r \to 0$. Then $\alpha_{j}(r,0) = \beta\big(r, \alpha_{j-1}(r,0)\big) \to 0$ as $r \to 0$ by \eqref{eq: beta r phi goes to (0,0)}. Therefore $\alpha_{2\kappa}(r, 0) \to 0$ as $r \to 0$. Also, \eqref{eq: theta limit to zero} gives $\theta( r,-\infty, 0) \to 0$ as $r \to 0$. Thus $k = 0$. Then successive iterations of \eqref{eq: beta at infinity} give
\begin{equation}
    \alpha_{2\kappa}(\infty,\phi) = \phi - (2\kappa)\tfrac{\pi}{2} = \phi - \kappa \pi.
\end{equation}
Putting it all together, for any $\gamma \in [-\infty, -\kappa]$, we have
\begin{equation}\label{eq: all together}
    \theta\left(\infty, \gamma, -\tfrac{\pi}{4}\right) = \theta\left(\infty, -\infty, -\tfrac{\pi}{4}\right) = \alpha_{2\kappa}\left(\infty, -\tfrac{\pi}{4}\right) = -\tfrac{\pi}{4} - \kappa \pi. 
\end{equation}

We are now ready to finish the proof. Since $\psi$ has winding number $n$, the corresponding Coulomb coupling is $\gamma_n$. Thus 
\begin{equation}
    \widetilde{\psi}(r) = \widetilde{R}(r)e^{i\widetilde{\phi}(r)} = R(r) T(r,\gamma_n )e^{i\phi(r)} = R(r)|Te^{i\phi(r)} |e^{i\theta(r, \gamma_n,\phi(r))}.
\end{equation}
We may therefore take $\widetilde{\phi}(r) = \theta\big(r, \gamma_n, \phi(r)\big)$ in \eqref{eq: psi tilde intro}. Equation \eqref{eq: theta limit to zero} implies $\widetilde{\phi}(0) = 0$. Taking $r \to \infty$ and using \eqref{eq: limits of phi(r) in thm 1}, we obtain
\begin{align}
    \widetilde{\phi}(\infty) &= \theta\big( \infty,\gamma_n, \phi(\infty)\big) \notag
    \\
    &= \theta\left(\infty,\gamma_n, -\tfrac{\pi}{4}-n\pi\right) \notag
    \\&= \theta\left(\infty,\gamma_n, -\tfrac{\pi}{4}\right) - n\pi \notag
    \\
    &= -\tfrac{\pi}{4} - \kappa \pi - n\pi.
\end{align}
The last two equalities follow from \eqref{eq: shift in theta} and \eqref{eq: all together}, respectively. Comparing with \eqref{eq: n tilde intro} gives $\widetilde{n} = n + \kappa$, thus completing the proof of the theorem.

Now we prove the first remark after Theorem \ref{thm: ultra main}. Suppose that $\gamma \leq -\kappa$
and $\widetilde{\psi}$ is a zero-energy eigenfunction
of $h_{+\kappa}$ with winding number $n+\kappa$.
By Proposition \ref{prop: intertwiner}, $\psi=T^{-1}\widetilde{\psi}$
is a zero-energy eigenfunction of $h_{-\kappa}$.
The above winding number argument implies that
$\psi$ has winding number $n$. Hence,
by Theorem \ref{thm: main 3}, $\gamma=\gamma_n$.
\end{proof}

\section{Concluding remarks}\label{sec: concluding remarks}

Theorem \ref{thm: ultra main} shows that the eigenvalue curves meet at zero energy in Minkowski spacetime and identifies the paired states. For the corresponding Dirac Hamiltonian in the Reissner–Weyl–Nordstr{\"o}m spacetime, the authors in \cite{KKLS} proved the existence of energy eigenvalues in the spectral gap and numerically simulated curves similar to Thaller's. However, in this setting, the behavior of the radial equation near the origin suggests that a crossing may shift away from zero. In Minkowski spacetime the square-integrable solutions with spin-orbit quantum numbers $\pm \kappa$ carry opposite powers $r^{\mp\kappa}$ multiplying the same exponential, as in \eqref{eq: near origin intro}. The difference of $2\kappa$ between these powers is what suggests the degree of our polynomial intertwiner. In the Reissner–Weyl–Nordstr{\"o}m spacetime the metric coefficient satisfies $f(r)\sim Z_*/r$ at the origin. See \cite[(2.9) and (2.10)]{KKLS}. Upon writing the radial equation in first-order form, the spin-orbit term is proportional to $\kappa/(rf)$ and hence remains bounded, while the anomalous-moment term is proportional to $1/(r^2f)$ and has a simple pole. The leading powers at the origin are therefore independent of the sign of $\kappa$. Thus the difference of exponents that suggested our polynomial intertwiner in Minkowski spacetime is absent in the Reissner--Weyl--Nordstr{\"o}m problem. Whether the two eigenvalue curves still meet at precisely zero energy remains open.

Also, the $\mu \to 0$ limit of our zero-energy intertwiner gives a connection with the exceptional couplings of Kalf and Schmidt \cite{KalfSchmidt2004, Schmidt2006}. To see why the same couplings arise, set $a = -\mu\gamma$ and $t = \log(r/a)$. In the radial system at energy $E$, the terms involving the mass and energy acquire a factor of $r= ae^t$ and hence vanish as $\mu \to 0$ for fixed $t$ and $\gamma$. The resulting $+\kappa$ system is precisely Schmidt's equation (4) in \cite{Schmidt2006}, with $k = \kappa$ and $c = \gamma$. Thus taking $E = 0$ from the outset, as we do in constructing the intertwiner $T$, leads to the same limiting equation that governs the exceptional couplings in the spectral stability problem. 
Under this scaling, $T$ converges to a polynomial in $e^{-t}$ that intertwines the limiting systems for $\pm \kappa$. With the normalization \eqref{eq: normalization}, its determinant is 
\begin{equation}\label{eq: det T mu limit}
    \lim_{\mu \to 0} \det T = \left(1 - \frac{\kappa^2}{\gamma^2} \right)\prod_{\ell = 1}^{\kappa-1} \left(1 - \frac{\kappa^2-\ell^2}{\gamma^2} \right)^2.
\end{equation}
To see this, multiply \eqref{eq: a2j} and \eqref{eq: b2j} by $\mu^{-2j}$. Passing to $\mu \to 0$ gives $B_j = -(\kappa^2 - j^2)A_j/(\gamma\kappa)$, where $(A_j, B_j) = \lim_{\mu \to 0}\mu^{-2j}(a_{2j},b_{2j}).$ Substitution into \eqref{eq: a2j} and iteration from $A_{\kappa} = 2^{2\kappa-1}$ yield $A_0 = (-1)^\kappa\prod_{\ell = 1}^{\kappa-1}\big(1 - (\kappa^2-\ell^2)/\gamma^2 \big)$, from which \eqref{eq: det T mu limit} follows since $\det T = a_0^2 - b_0^2$. In the open interval $(-\kappa, 0)$, the zeros of \eqref{eq: det T mu limit} are exactly Schmidt's exceptional couplings $\gamma = -\sqrt{2\kappa j - j^2}$, for $1 \leq j < \kappa$, as one sees by setting $\ell = \kappa -j$. 

Assume $0 < \mu < 1/(2\kappa^2)$, and consider integers $\kappa \geq 2$ and $0 \leq n < \kappa$. Any zero $\gamma_n$ of $E_{n, +\kappa}$ must lie in $(-\kappa, 0)$. Indeed if $\gamma_n \leq -\kappa$, the inverse intertwiner would produce a zero-energy eigenfunction with spin-orbit quantum number $-\kappa$ and negative winding number $n - \kappa < 0$. On the other hand, Theorem \ref{thm: ultra main} gives $\ker h_{-\kappa} = \{0\}$ throughout the interval $(-\kappa, 0)$. 

\begin{figure}[htbp]
  \centering
  \includegraphics[width=0.74\linewidth]{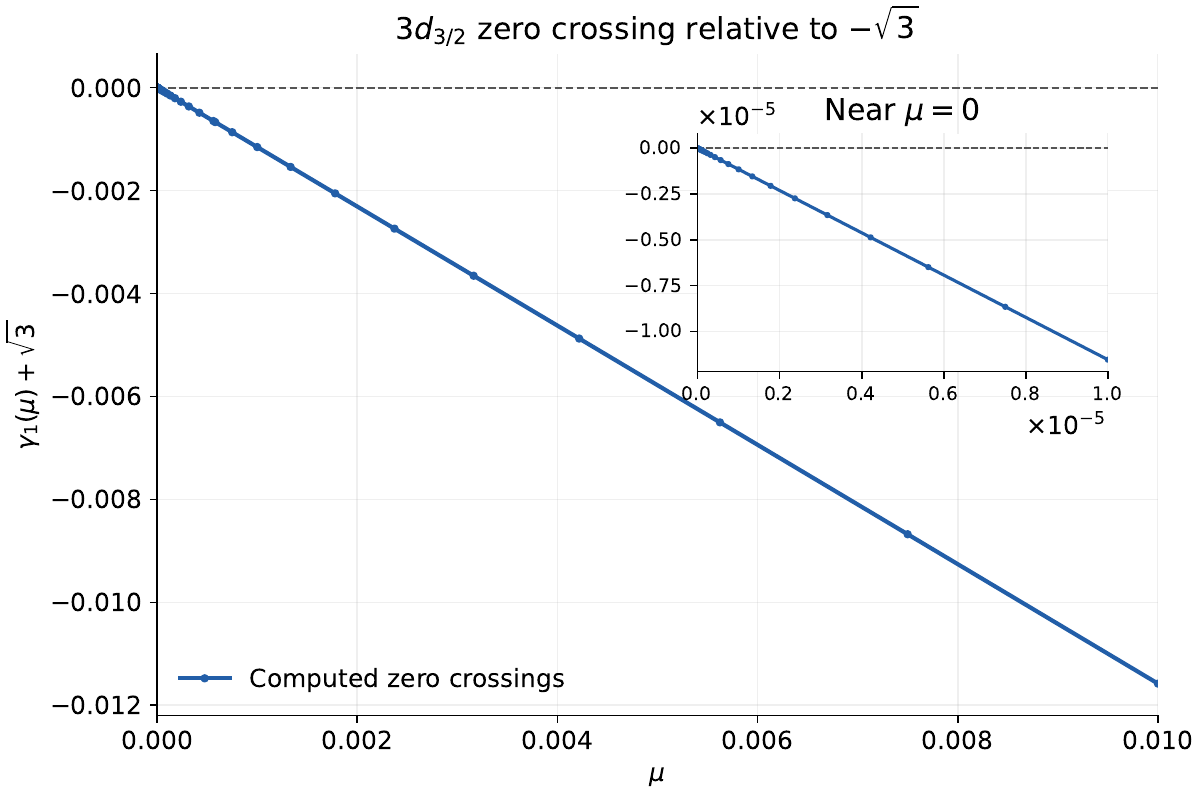}
  \caption{\small{Numerically computed values of $\gamma_1(\mu) + \sqrt{3}$, where $\gamma_1(\mu)$ is the coupling at which the $3d_{3/2}$ state has zero energy. The data suggest that $\gamma_1(\mu)$ approaches the exceptional coupling $-\sqrt{3}$ as $\mu \to 0$. }}
  \label{fig: mu to zero}
\end{figure}

Thus $\det T = 0$ at $\gamma = \gamma_n$, since otherwise the argument of Proposition \ref{prop: intertwiner} would give an isomorphism between the two kernels. 
By \eqref{eq: det T mu limit}, any limit point of such zeros in $(-\kappa, 0)$ as $\mu \to 0$ is one of Schmidt's exceptional couplings. For $\kappa = 2$, the only such coupling is $-\sqrt{3}$, and  Figure \ref{fig: mu to zero} suggests that the zero $\gamma_1(\mu)$ of the $3d_{3/2}$ curve approaches this value. This raises the following question. For each $1 \leq n < \kappa$, does $E_{n,+\kappa}(\gamma)$ have a zero $\gamma_{n}(\mu)$ for all sufficiently small $\mu > 0$ which limits to $-\sqrt{2\kappa n - n^2}$? 



\newpage

\newpage

\appendix
\section{Proofs of auxiliary lemmas}

\subsection{Proof of Lemma \ref{lem: d is continuous}}\label{appendix proof}

The proof of Lemma \ref{lem: d is continuous} makes use of the parameter-dependent contraction mapping theorem, which we briefly review. 

Let $(\mathcal{K}, d)$ be a complete metric space. Let $I$ be a topological space. The family of maps $\{\mathcal{T}_\gamma\colon \mathcal K \to \mathcal K\}_{\gamma \in I}$ is \emph{uniformly contracting} if there is a constant $0 < \lambda < 1$ such that 
\begin{equation}
    d(\mathcal T_\gamma q_1, \mathcal T_\gamma q_2) \leq \lambda d(q_1, q_2)
\end{equation}
for every $\gamma \in I$ and every $q_1, q_2 \in \mathcal{K}$.

\begin{theorem}[Parameter-dependent contraction mapping theorem]\label{thm: par-dep contr}
Let $(\mathcal K, d)$ be a nonempty complete metric space.  Assume $\{\mathcal T_\gamma\colon \mathcal K \to \mathcal K\}_{\gamma \in I}$ is uniformly contracting and the map $\gamma \mapsto \mathcal T_\gamma q$ is continuous on $I$ for each $q \in \mathcal{K}$. Then, for each $\gamma \in I$, there is a unique fixed point $q_\gamma \in \mathcal{K}$ satisfying $\mathcal{T}_\gamma q_\gamma = q_\gamma$, and the map $\gamma \mapsto q_\gamma$ is continuous.
\end{theorem}

The proof is routine: By the Banach fixed-point theorem, each $T_\gamma$ has a unique fixed point
$q_\gamma$. Uniform contraction and the triangle inequality give
$d(q_\gamma, q_{\gamma_0}) \le (1-\lambda)^{-1} d(T_\gamma q_{\gamma_0}, T_{\gamma_0} q_{\gamma_0})$,
which tends to $0$ as $\gamma \to \gamma_0$ by assumption.

\medskip


\noindent\emph{Proof of Lemma \ref{lem: d is continuous}.}
It suffices to prove continuity of both $\gamma \mapsto \phi_0(r, \gamma)$ and $\gamma \mapsto \phi_\infty(r, \gamma)$. We prove the former; the proof for the latter follows the same strategy. 

Consider the transformation $x = 1/r$ and $y_0(x) = \psi_0(1/x)$. Then $y_0 = (y^1_0, y^2_0)$ solves \eqref{eq: y prime}. Define 
\begin{equation}\label{eq: q_0(x)}
    q_0(x) = \frac{y^2_0(x)}{y^1_0(x)}.
\end{equation}
From \eqref{eq: psi0}, we have the boundary condition 
\begin{equation}
    q_0(x) \to 0 \quad \text{ as } \quad x \to \infty.
\end{equation}
Differentiating \eqref{eq: q_0(x)} shows that $q_0(x)$ satisfies the following Riccati equation 
\begin{equation}\label{eq: Riccati}
    q'(x) = b_\gamma(x)q(x) + F_\gamma\big(x,q(x)\big),
\end{equation}
where 
\begin{equation}\label{eq: b and F}
    b_\gamma(x) := -2\mu\gamma - \frac{2\kappa}{x} \quad \text{ and } \quad F_\gamma(x,q) := -\frac{\gamma}{x}(1+q^2) + \frac{(1+E)q^2 - (1-E)}{x^2}.
\end{equation}
Integrating \eqref{eq: Riccati} from $x$ to $T$ yields
\begin{equation}
    q_0(x) = e^{-\int_x^Tb_\gamma(s)ds}q_0(T) - \int_x^T\exp\left(-\int_x^tb_\gamma(s)ds \right) F_\gamma\big(t, q_0(t)\big) dt .
\end{equation}
Letting $T \to \infty$, the first term above vanishes. Thus
\begin{equation}
    q_0(x) = -\int_x^\infty \exp\left(-\int_x^tb_\gamma(s)ds \right) F_\gamma\big(t, q_0(t)\big)dt.
\end{equation}

Consider the Banach space of bounded continuous functions equipped with the supremum norm,
\begin{equation}
    \mathcal{B} = C_b\big([X,\infty), \R \big) \quad \text{ and } \quad  \norm{q}_\infty = \sup_{x \geq X} |q(x)|.
\end{equation}
Consider its closed unit ball 
\begin{equation}
    \mathcal{K} = \{q \in \mathcal{B} \mid \norm{q}_\infty \leq 1\}.
\end{equation}
For each $\gamma < 0$, define the operator
\begin{equation}
    (\mathcal{T}_\gamma q)(x) = -\int_x^\infty \exp\left(-\int_x^tb_\gamma(s)ds \right) F_\gamma\big(t, q(t)\big)dt.
\end{equation}

\noindent {\bf Claim 1:} Fix $\gamma_0 < 0$. There is a compact interval $I = [\gamma_0 - \varepsilon, \gamma_0 + \varepsilon] \subset (-\infty, 0)$ and an $X$ large enough such that the family $\{\mathcal{T}_\gamma \colon \mathcal{K} \to \mathcal{K}\}_{\gamma \in I}$ is uniformly contracting.

\medskip

\noindent{\bf Claim 2:} For each $q \in \mathcal K$, the map $\gamma \mapsto \mathcal{T}_\gamma q$ is continuous.

\medskip

\emph{Proof of Claim 1}. First, we show $T_\gamma(\mathcal{K}) \subset \mathcal{K}$. From \eqref{eq: b and F}, it's clear that if $\varepsilon > 0$ is small enough and $X \geq 1$ is large enough, then there are constants $c,C > 0$ such that for all $x \geq X$, $\gamma \in I$, and $q \in \mathcal{K}$, we have
\begin{equation}\label{eq: estimates}
    b_\gamma(x) \geq c, \qquad  |F_\gamma(x,q)| \leq \frac{C}{x}, \qquad \left|\frac{\partial F_\gamma}{\partial q}(x,q) \right| \leq \frac{C}{x}.
\end{equation}
The first two estimates in \eqref{eq: estimates} together imply
\begin{equation}\label{eq: q decays}
    \big|(\mathcal T_\gamma q)(x)\big| \leq \int_x^\infty e^{-c(t-x)}\frac{C}{t}dt \leq \frac{C}{X}\int_x^\infty e^{-c(t-x)}dt = \frac{C}{cX}.
\end{equation}
Taking $X$ large enough so that $C/(cX) < 1$, it follows that $\mathcal{T}_\gamma(\mathcal K) \subset \mathcal K$. Now we show $T_\gamma \colon \mathcal{K} \to \mathcal K$ is a contraction. The mean value theorem applied to the third estimate in \eqref{eq: estimates} shows that 
\begin{equation}
    \big|F_\gamma\big(x,q_1(x)\big) - F_\gamma\big(x,q_2(x)\big)\big| \leq \frac{C}{x}\big|q_1(x) - q_2(x)\big| \quad \text{ for } \quad q_1, q_2 \in \mathcal{K}. 
\end{equation}
Plugging this into the integral operator gives
\begin{equation}
    \big|(\mathcal T_\gamma q_1)(x) -(\mathcal T_\gamma q_2)(x)\big| \leq \int_x^\infty e^{-c(t-x)}\frac{C}{t}\big|q_1(t) - q_2(t)\big|dt \leq \frac{C}{cX} \norm{q_1 - q_2}_\infty.
\end{equation}
Thus, $T_\gamma$ is a contraction. This proves Claim 1.

\medskip

\emph{Proof of Claim 2.} Fix $\gamma_0 < 0$. We prove continuity at $\gamma_0$. Let $I$ and $X$ be given from Claim 1. For $\gamma \in I$ and $t \geq x \geq X$, define
\begin{equation}
    K_\gamma(x,t) = e^{-A_\gamma(x,t)} \quad \text{ where } \quad A_\gamma(x,t) = \int_x^t b_\gamma(s) ds. 
\end{equation}
By the mean value theorem applied to the exponential function, there is a $\xi$ between $A_\gamma(x,t)$ and $A_{\gamma_0}(x,t)$ such that
\begin{equation}\label{eq: K estimate 1}
    \big|K_\gamma(x,t) - K_{\gamma_0}(x,t)\big| = e^{-\xi}\big|A_\gamma(x,t) - A_{\gamma_0}(x,t) \big| = e^{-\xi} 2\mu|\gamma-\gamma_0|(t-x).
\end{equation}
From the first estimate in \eqref{eq: estimates}, both $A_\gamma(x,t)$ and $A_{\gamma_0}(x,t)$ are bounded below by $c(t-x)$; thus the same holds for $\xi$. 
Plugging this into \eqref{eq: K estimate 1} gives
\begin{equation}\label{eq: K estimate 2}
       \big|K_\gamma(x,t) - K_{\gamma_0}(x,t)\big| \leq 2\mu|\gamma - \gamma_0|(t-x)e^{-c(t-x)}.
\end{equation}
Also,
\begin{equation}\label{eq: F estimate}
    \big|F_\gamma\big(t,q(t)\big) - F_{\gamma_0}\big(t,q(t)\big)\big| = \frac{|\gamma - \gamma_0|}{t}\big(1 + q(t)^2\big) \leq \frac{2|\gamma-\gamma_0|}{t}.
\end{equation}
Using the triangle inequality, \eqref{eq: K estimate 2}, \eqref{eq: F estimate}, and the second estimate from \eqref{eq: estimates}, we arrive at
\begin{align}
    \big|(\mathcal T_\gamma q)(x) - (\mathcal T_{\gamma_0}q)(x)\big| &= \left|\int_x^\infty K_\gamma(x,t)F_\gamma\big(t,q(t)\big)dt - \int_x^\infty K_{\gamma_0}(x,t)F_{\gamma_0}\big(t,q(t)\big)dt \right| \notag
    \\
    &\leq \int_x^\infty \big|K_\gamma(x,t) - K_{\gamma_0}(x,t)\big| \big|F_\gamma\big(t,q(t)\big)\big|dt \notag
    \\
    &\qquad + \int_x^\infty K_{\gamma_0}(x,t) \big|F_\gamma\big(t,q(t)\big) - F_{\gamma_0}\big(t,q(t)\big) \big|dt \notag
    \\
    &\leq |\gamma - \gamma_0|\int_x^\infty e^{-c(t-x)}\frac{2\mu C(t-x)}{t}dt + |\gamma-\gamma_0|\int_x^\infty K_{\gamma_0}(x,t)\frac{2}{t}dt \notag
    \\
    &\leq |\gamma - \gamma_0| \int_x^\infty e^{-c(t-x)}\left(\frac{2\mu C(t-x)}{t} +\frac{2}{t}\right)dt \notag
    \\
    &\leq \frac{|\gamma-\gamma_0|}{X}\int_x^\infty e^{-c(t-x)}\big(2\mu C(t-x)+2\big)dt \notag
    \\
    &= \frac{|\gamma-\gamma_0|}{X}\left(\frac{2\mu C}{c^2} + \frac{2}{c} \right).
\end{align}
Taking the supremum over $x \geq X$, we conclude
\begin{equation}
    \norm{\mathcal T_\gamma q - \mathcal T_{\gamma_0} q}_\infty \leq \frac{1}{X}\left(\frac{2\mu C}{c^2} + \frac{2}{c} \right)|\gamma - \gamma_0|.
\end{equation}
Thus, $\gamma \mapsto \mathcal{T}_\gamma q$ is continuous, proving Claim 2.

\medskip

Claims 1 and 2 together with Theorem \ref{thm: par-dep contr} imply that the map $\gamma \mapsto q_\gamma$ is continuous, where $q_\gamma \in \mathcal{K}$ is the unique fixed point satisfying $\mathcal{T}_\gamma q_\gamma = q_\gamma$. We want to show $q_\gamma = q_0$, where $q_0$ was given by \eqref{eq: q_0(x)}. (Note $q_0 \neq q_{\gamma = 0}$; the latter is not even in our parameter space.)
Recall that $q_0 = y_0^2/y_0^1$. Define $y_1$ by solving
\begin{equation}\label{eq: y1 prime}
    y_1' = \left[\mu\gamma + \frac{\kappa}{x} + \left(\frac{\gamma}{x} - \frac{1+E}{x^2}\right)q_\gamma(x) \right]y_1,
\end{equation}
with an arbitrary initial condition, say $y_1(X) = 1$, and set 
\begin{equation}
    y_2(x) = q_\gamma(x)y_1(x).
\end{equation}
Since $q_\gamma$ solves the Riccati equation \eqref{eq: Riccati}, direct substitution shows that $y = (y_1, y_2)$ solves the original linear system \eqref{eq: y prime}. The argument used in \eqref{eq: q decays} shows that $|q_\gamma(x)| = O(x^{-1})$ as $x \to \infty$. Integrating \eqref{eq: y1 prime} and using $(\tfrac{\gamma}{x} - \tfrac{1+E}{x^2})q_\gamma(x) = O(x^{-2})$ as $x \to \infty$, we find 
\begin{equation}
    y_1(x) = C e^{\mu \gamma x}x^\kappa \big(1 + o(1)\big) \quad \text{ as } \quad x \to \infty
\end{equation}
for some $C > 0$. Since $q_\gamma(x) \to 0$ as $x \to \infty$, we have 
\begin{equation}
    y(x) = C e^{\mu\gamma x}x^\kappa\big(e_1 + o(1)\big) \quad \text{ as } \quad x \to \infty.
\end{equation}
This solution is square-integrable near $r = 0$ (i.e., near $x = \infty$). By uniqueness of the square-integrable solution established in Proposition \ref{prop: winding number}, it follows that $y(x)$ is a nonzero multiple of $y_0(x)$. Thus, 
\begin{equation}
    q_\gamma(x) = q_0(x) = \tan \phi_0(1/x, \gamma).
\end{equation}
Since $q_\gamma(x) \to 0$ as $x \to \infty$ and $\phi_0(0, \gamma) = 0$, we have for $x \geq X$ 
\begin{equation}
    \phi_0(1/x,\gamma) = \arctan q_\gamma(x).
\end{equation}
In particular, $\gamma \mapsto \phi_0(1/X, \gamma)$ is continuous. The right-hand side of \eqref{eq: phi prime} is smooth in $(r, \phi, \gamma)$, so, by the standard continuous-dependence theorem for initial-value problems, continuity at $r_0 = 1/X$ implies continuity of $\gamma \mapsto \phi_0(r, \gamma)$ for every fixed $r > 0$.

The proof of continuity of $\gamma \mapsto \phi_\infty(r, \gamma)$ is analogous, starting from \eqref{eq: y prime 2}. Hence $d_r(\gamma)$ is continuous for every fixed $r > 0$, completing the proof of Lemma \ref{lem: d is continuous}.
\qed

\subsection{Proof of Lemma \ref{lem: T as gamma to -infty}}\label{sec: proof of T to -infty}

Before proving Lemma \ref{lem: T as gamma to -infty}, we motivate why it is plausible. First, observe from the descending scheme \eqref{eq: a2j}-\eqref{eq: d2j} that the coefficients of $T(r,\gamma)$ are polynomials in $1/\gamma$. Consequently, they have well-defined limits as $\gamma \to -\infty$. Write 
\begin{equation}\label{eq: T negative infinity}
    T_{-\infty}(r) := \lim_{\gamma \to -\infty}T(r,\gamma).
\end{equation}
Recall from \eqref{eq: T prime commutation} that
\begin{equation}
    T' = [X,T] + \frac{\gamma}{r}[J,T] - \frac{\kappa}{r}\{Z,T\} - \frac{\mu\gamma}{r^2}[Z,T].
\end{equation}
Dividing by $\gamma$ and passing to the limit $\gamma \to -\infty$ gives
\begin{equation}\label{eq: comm relation J Z}
    [J - \tfrac{\mu}{r}Z, T_{-\infty} ] = 0.
\end{equation}
Consequently, $T_{-\infty}$ commutes with any matrix of the form 
\begin{equation}
    B(r) = \alpha(r) I - J + \frac{\mu}{r}Z = \begin{pmatrix} 
\alpha(r) + \tfrac{\mu}{r} & 1
\\
-1 & \alpha(r) - \tfrac{\mu}{r}
    \end{pmatrix}.
\end{equation}
If it were the case that $T_{-\infty} = B(r)^k$ for some nonnegative integer $k$, then the $\tfrac{1}{r}$-polynomial structure of $T_{-\infty}$  and the constancy of its determinant suggest that $\alpha(r) = \pm \tfrac{\mu}{r}$ and $k = 2\kappa$. The positive choice agrees with \eqref{eq: relation 1} and the normalization \eqref{eq: normalization}. This motivates the choice of $B(r)$ appearing in Lemma \ref{lem: T as gamma to -infty}, which we now establish. 

\medskip

\begin{proof}[Proof of Lemma \ref{lem: T as gamma to -infty}]
Introduce the variable 
\begin{equation}
    x := \frac{\mu}{r},
\end{equation}
and write
\begin{equation}
    T_{-\infty} = aI + bX + cJ + dZ,
\end{equation}
where we regard $a,b,c,d$ as polynomials in $x$. The commutation relation \eqref{eq: comm relation J Z} gives 
\begin{equation}\label{eq: b and d}
    b = 0 \quad \text{ and } \quad d= -xc.
\end{equation}
Moreover, passing to the limit $\gamma \to -\infty$
in the first equation of \eqref{eq: a b c d prime}, we obtain
\[
    \frac{da}{dr}=-\frac{2\kappa}{r}d.
\]
Expressing this equation in terms of $x$ and using
\eqref{eq: b and d} gives
\begin{equation}\label{eq: limiting a derivative}
    \frac{da}{dx}=-2\kappa c.
\end{equation}

Recall that the determinant of $T(r,\gamma)$
is independent of $r$. Consequently, the determinant
of $T_{-\infty}$ is independent of $x$. Using
\eqref{eq: b and d} and
\eqref{eq: limiting a derivative}, we obtain
\begin{equation}
\begin{split}
    \det T_{-\infty}
    &= a^2+c^2-d^2 \\
    &= a^2+(1-x^2)c^2 \\
    &= a^2+\frac{1-x^2}{4\kappa^2}
       \left(\frac{da}{dx}\right)^2.
\end{split}
\end{equation}
Differentiating with respect to $x$ gives
\[
    0=\frac{a'}{2\kappa^2}
    \left[(1-x^2)a''-xa'+4\kappa^2a\right],
\]
where primes now denote differentiation with respect
to $x$. Since $a$ is a nonconstant polynomial, it
follows that
\begin{equation}\label{eq: Chebyshev differential equation}
    (1-x^2)a''-xa'+4\kappa^2a=0.
\end{equation}
This is the Chebyshev differential equation of degree
$2\kappa$. Let $\mathcal T_k$ and $\mathcal U_k$
denote the Chebyshev polynomials of the first and
second kinds, respectively. The normalization \eqref{eq: normalization}
gives
\[
    a(x)=2^{2\kappa-1}x^{2\kappa}
    + \text{lower-order terms}.
\]
Since the polynomial solution of
\eqref{eq: Chebyshev differential equation}
is unique up to a multiplicative constant, and since
the leading coefficient of $\mathcal T_{2\kappa}$
is $2^{2\kappa-1}$, we conclude that
\begin{equation}
    a(x)=\mathcal T_{2\kappa}(x).
\end{equation}
Then, using the differentiation identity
\[
    \mathcal T_k'(x)=k\mathcal U_{k-1}(x),
\]
equations \eqref{eq: b and d} and
\eqref{eq: limiting a derivative} give
\begin{equation}
\begin{split}
    c(x)&=-\mathcal U_{2\kappa-1}(x),\\
    d(x)&=x\mathcal U_{2\kappa-1}(x).
\end{split}
\end{equation}
Thus,
\begin{equation}\label{eq: limiting T Chebyshev}
\begin{split}
    T_{-\infty}
    &=\mathcal T_{2\kappa}(x)I
    +\mathcal U_{2\kappa-1}(x)(xZ-J)\\
    &=\mathcal T_{2\kappa}(x)I
    +\mathcal U_{2\kappa-1}(x)(B-xI).
\end{split}
\end{equation}
On the other hand, 
the Cayley--Hamilton theorem gives
\[
    B^2-2xB+I=0.
\]
Using this relation and the recursive relations for
the Chebyshev polynomials, a straightforward induction
shows that, for every integer $k\geq 1$,
\begin{equation}\label{eq: powers of B Chebyshev}
    B^k=\mathcal T_k(x)I
    +\mathcal U_{k-1}(x)(B-xI).
\end{equation}
Taking $k=2\kappa$ and comparing with
\eqref{eq: limiting T Chebyshev} yields
\[
    T_{-\infty}(r)=B(r)^{2\kappa},
\]
completing the proof.
\end{proof}

\section*{Acknowledgements}
The author is grateful to Shadi Tahvildar-Zadeh and Michael Kiessling for bringing Thaller's conjecture to his attention.

\section*{AI Use Declaration}
Artificial intelligence played an integral part in the development of this paper. The author initially posed Thaller's conjecture to Claude Opus 5.5, which, through numerical investigations, identified the need to modify the conjecture for $|\kappa| \geq 2$. Subsequent interactions with Claude led to heuristic proofs of the zero-energy pairing for $\kappa = \pm 1$ and $\kappa = \pm 2$. 

Working with ChatGPT Astra 6.1, the author developed these arguments into rigorous proofs and  investigated their extension to arbitrary $|\kappa|$. A key step in the general proof came from ChatGPT Astra 6.2's observation that the action of the intertwiner on winding numbers could be determined by passing to the strong-coupling limit $\gamma \to -\infty$. In this limit, the winding-number shift can be computed by a geometric argument that applies to every $|\kappa|$, avoiding the need to count zeros of polynomials of increasing degree.

The author also used AI tools for symbolic computations, numerical simulations, literature research, and refinement of the exposition. Throughout the process, the author examined, corrected, and refined the proposed arguments. The author has verified the mathematical arguments presented in this paper and takes full responsibility for its content.

\end{document}